\documentclass[aps,pre,reprint,superscriptaddress,floatfix]{revtex4-2}

\usepackage{amsmath,amssymb,amsthm}
\usepackage{graphicx}
\usepackage{bm}
\usepackage[colorlinks=true,linkcolor=blue,citecolor=blue,urlcolor=blue]{hyperref}
\usepackage{orcidlink}

\newtheorem{theorem}{Theorem}
\newtheorem{proposition}{Proposition}
\newtheorem{lemma}{Lemma}

\newcommand{\dd}{\mathrm{d}}
\newcommand{\KL}{\mathrm{KL}}
\newcommand{\ee}{\mathrm{e}}
\newcommand{\tr}{\mathrm{tr}}
\newcommand{\Tr}{\mathrm{Tr}}
\newcommand{\ii}{\mathrm{i}}
\newcommand{\T}{\mathsf{T}}

\begin{document}

\title{Count thresholds for discriminating Kubo, exchange and anharmonic dephasing from spontaneous line shapes}

\author{Gustavo Ramon Silva da Conceição\,\orcidlink{0009-0004-3655-431X}}, \author{Joel F\'elix Silva Diniz Filho\,\orcidlink{0000-0001-7525-2403}}

\email{joel.felix@ufma.br}

\affiliation{Coordination of the Licentiate Degree Program in Natural Sciences -- Physics, CCBA,
Federal University of Maranh\~ao, Bacabal, Maranh\~ao 65700-000, Brazil}

\date{\today}

\begin{abstract}
How much data is needed to tell which of two non-nested stochastic processes produced a spectral line? We address this inference problem for
a frequency modulated by functionals of Ornstein--Uhlenbeck processes: linear Gaussian (Kubo) modulation, quadratic exchange coupling to a damped
oscillator, intrinsic anharmonicity, and exchange with fractional memory. A matrix Riccati equation, linearized by a Hamiltonian system, gives exact
correlation functions and Fisher matrices. The cumulants of the accumulated phase scale differently with temperature: for Kubo modulation the first two are linear in $T$ and
the others vanish, whereas the $n$th cumulant grows as $T^{n}$ for exchange and anharmonicity. Our main result is a count threshold $N^{*}$, defined by
Kullback--Leibler projections and calibrated by Monte Carlo model selection: at $N=N^{*}$ exchange data are assigned correctly in 93\% and 96.5\% of 200 replicas in two
temperature windows, and very strong evidence in most data sets takes two to four times $N^{*}$. The information is governed by the strongest
coupling in the data and not by the width of the temperature window, because the asymmetry of a single strongly coupled line already excludes Kubo modulation; widths and shifts alone need 6 to 20 times more counts. We also prove a bound on
model error: if the misfit exceeds one quarter of the discriminating divergence, the verdict is not guaranteed at any number of counts. In the
envelope limit only the ratio $g/\Omega^{2}$ of coupling to squared mode frequency is identifiable, a structural degeneracy. As an illustration, we apply the criterion to measured Raman spectra of two rare-earth molybdates.
The counts exceed $N^{*}$ by factors of 140 and 352, but the misfit exceeds its limit by factors of 16 and 6, so the criterion returns no conclusive verdict on the mechanism.
\end{abstract}

\maketitle

\section{Introduction}
\label{sec:intro}

Two stochastic processes can leave almost the same trace in a measured spectrum. When neither model contains the other,
parameter uncertainties do not tell which of them produced the data. What decides is the divergence between the
two predicted distributions after the wrong model has been adjusted as well as it can be, multiplied by the number of
events recorded. In this paper we compute that product for processes that modulate the frequency of an oscillator
through linear and quadratic functionals of Ornstein--Uhlenbeck (OU) processes~\cite{Uhlenbeck1930}, turn it into a count
threshold $N^{*}$, and calibrate the threshold by Monte Carlo model selection. The question is one of inference between
non-nested models~\cite{White1982,Vuong1989}, and vibrational line shapes are the case in which we work it out.

The setting is that of the stochastic theory of Anderson and Kubo~\cite{Anderson1954,Kubo1954,Kubo1962}: the transition
frequency is a random process, the line shape is the Fourier transform of its characteristic functional, and the
competition between amplitude and correlation time of the fluctuations produces motional narrowing. A linear
functional of an OU process gives Gaussian modulation, with two nonzero cumulants. A quadratic one is non-Gaussian and has cumulants of
all orders, and its characteristic functional follows from classical results on quadratic functionals of Gaussian
processes~\cite{CameronMartin1945,Siegert1958,BrycDembo1997}. For a coordinate in equilibrium with its bath, the
fluctuation--dissipation theorem~\cite{Kubo1966} fixes the noise intensity by the temperature. A
series of spectra recorded at several temperatures therefore scales the noise in a known way while the dynamics stays the
same, and each cumulant of the accumulated phase responds with its own power of $T$. This scaling is what separates the
two classes of model.

The same calculation has a geometric side. The Fisher matrix is the metric of the manifold of predicted distributions, a
construction also used to define thermodynamic length~\cite{Crooks2007} and to relate stochastic thermodynamics to
information geometry~\cite{Ito2018}. In multiparameter models its eigenvalues often spread over many
decades, and the model is then called sloppy~\cite{Transtrum2011,Machta2013,Transtrum2015,Quinn2023}. The exchange model studied here has
a limit in which the smallest eigenvalue vanishes. When the low-frequency mode of frequency $\Omega$ is much faster than its own
damping, only the ratio $g/\Omega^{2}$ of the quadratic coupling to the squared frequency enters the spectrum, and
no number of counts separates $g$ from $\Omega$. We derive this structural degeneracy and show
that its direction is already visible at ordinary parameter values.

Vibrational spectroscopy supplies the motivation. Linear coupling of a vibration to a Gaussian bath gives the Kubo
picture~\cite{Kubo1962,Oxtoby1981,Schweizer1982,Skinner2008}; quadratic (``exchange'') coupling of a high-frequency mode to a thermally populated
low-frequency mode modulates the frequency by the square of a Gaussian
coordinate~\cite{Harris1977,Shelby1979,HsuSkinner1984,SkinnerHsu1986,NitzanPersson1985,LangrethPersson1991}; intrinsic anharmonicity makes the
frequency depend on the amplitude of the mode itself~\cite{Dykman1971,Dykman1980}; and the low-frequency mode may carry
memory~\cite{Zwanzig1961,Mori1965}. In solids, anharmonic decay adds widths that also grow with
temperature~\cite{Klemens1966,Balkanski1983,Menendez1984}. A mechanism is often assigned from the temperature dependence of
the width and the shift, as in the original exchange analysis~\cite{Harris1977,Shelby1979}, and we are not aware of an estimate of how many counts
such an assignment needs.

A related ambiguity is known for dispersively coupled nanomechanical modes. Zhang and Dykman~\cite{ZhangDykman2015} noted that a
Lorentzian linear spectrum does not reveal whether its width comes from decay or from frequency fluctuations, and proposed
resonant driving to tell them apart~\cite{Zhang2014,ZhangDykman2015}, which was confirmed experimentally~\cite{Maillet2017}. Driving is not
available in a standard spontaneous Raman experiment, where the line shapes are all there is.

The paper is organized around the information that a series of line shapes carries. Section~\ref{sec:exact} writes the models
in one representation, a matrix Riccati equation equivalent to a linear Hamiltonian system, which gives closed-form
correlation functions and exact parameter derivatives. It is a compact reformulation of known results, and its use here is to make
exact divergences and Fisher matrices cheap to compute. Section~\ref{sec:scaling} derives the thermal scaling of the cumulants, on
which the discrimination rests. Section~\ref{sec:stats} defines $N^{*}$, relates it to the evidence scale of Kass and
Raftery~\cite{KassRaftery1995} and to the Bayesian information criterion, and Sec.~\ref{sec:results} locates the information in the
shape of the most strongly coupled lines. Sections~\ref{sec:mc} and~\ref{sec:robust} calibrate the threshold on
simulated data and bound the effect of everything the models leave out: when the misfit exceeds a quarter of the
discriminating divergence, the verdict is no longer guaranteed at any number of counts. Section~\ref{sec:envelope} treats the degeneracy of the envelope limit. The
application to measured Raman spectra of two rare-earth molybdates comes last, in Sec.~\ref{sec:experiment}. It is
illustrative: it shows how the criterion behaves when the mechanism is unknown, and no result of the preceding sections depends on it.

The analysis is restricted to classical stochastic modulation, under the conditions stated in Sec.~\ref{sec:regime}. The proofs are given in
Appendices~\ref{app:riccati} (Riccati representation), \ref{app:duffing} (anharmonic line shape) and \ref{app:envelope}
(envelope limit), and Appendix~\ref{app:prony} describes the embedding of the fractional kernel. Complete tables of the robustness, memory and
experimental fits are in the Supplemental Material~\cite{SM}, and the data and versioned scripts are in Ref.~\cite{Zenodo}.

\section{Stochastic models}
\label{sec:model}

\subsection{Frequency modulation}

We start from a microscopic form that produces the four types of modulation studied here. Consider a high-frequency Raman-active mode $Q_h$ (reduced mass $\mu_h$, frequency $\omega_h$) coupled to a
low-frequency mode $q$ (unit mass, frequency $\Omega$), to a bath coordinate $\zeta$, and to itself:
\begin{align}
H&=\frac{P_h^{2}}{2\mu_h}+\frac{\mu_h\omega_h^{2}}{2}Q_h^{2}+\frac{\beta_4}{4}Q_h^{4}
+\frac{k_{hq}}{2}Q_h^{2}q^{2}+\chi\,Q_h^{2}\zeta\nonumber\\
&\quad+H_q+H_\zeta+H_{hB} .
\label{eq:H}
\end{align}
Here $H_q$ and $H_\zeta$ contain the dynamics of the slow coordinates and their own baths, and $H_{hB}$ couples $Q_h$
linearly to a bath that causes energy relaxation. The quadratic couplings in Eq.~\eqref{eq:H} renormalize the
squared frequency of the high mode,
\begin{equation}
\omega_h^{2}\;\longrightarrow\;\omega_h^{2}+\frac{k_{hq}\,q^{2}+2\chi\,\zeta}{\mu_h}.
\label{eq:renorm}
\end{equation}
Since $q$ and $\zeta$ vary slowly on the scale $\omega_h^{-1}$ and the corrections are small, expanding the square
root gives
\begin{equation}
\omega(t)\simeq\omega_h+\underbrace{a\,\zeta(t)}_{\rm K}+\underbrace{g\,q(t)^{2}}_{\rm X}
+\underbrace{g_{\rm A}\,|u(t)|^{2}}_{\rm A},
\label{eq:omega}
\end{equation}
with
\begin{equation}
a=\frac{\chi}{\mu_h\omega_h},\qquad g=\frac{k_{hq}}{2\mu_h\omega_h},\qquad g_{\rm A}=\frac{3\beta_4}{2\mu_h\omega_h}.
\label{eq:couplings}
\end{equation}
The last term is the amplitude-dependent frequency of the quartic oscillator, written with the slow complex
amplitude $u$ defined by $Q_h=u\,\ee^{-\ii \omega_h t}+\mathrm{c.c.}$; for $Q_h=A_0\cos\omega_h t$ it reduces to the
familiar shift $3\beta_4A_0^{2}/(8\mu_h\omega_h)$. The labels K (Kubo), X (exchange), A (anharmonic) and, below,
G (exchange with memory) denote the four models.

\subsection{Line shape}

For a band dominated by the isotropic part of the polarizability, the Raman intensity is proportional to the
Fourier transform of the dipole-like correlation function of $Q_h$. Near $\omega\simeq\omega_h$,
\begin{equation}
I(\omega)\propto\frac{1}{\pi}\,\mathrm{Re}\int_{0}^{\infty}\!\dd t\;\ee^{-\ii (\omega-\omega_h)t}\,\Phi(t)\,\ee^{-\Gamma_0 t},
\label{eq:I}
\end{equation}
where the normalized correlation function is
\begin{equation}
\Phi(t)=
\begin{cases}
\Bigl\langle \exp\Bigl[\ii \displaystyle\int_0^t\delta\omega(s)\,\dd s\Bigr]\Bigr\rangle, & \text{K, X, G},\\[2ex]
\dfrac{\langle u(t)u^{*}(0)\rangle}{\langle |u|^{2}\rangle}, & \text{A},
\end{cases}
\label{eq:Phi}
\end{equation}
with $\delta\omega=\omega-\omega_h$. For K, X and G the rate $\Gamma_0$ collects population relaxation and fast
dephasing not described by the model. For A the amplitude damping $\Gamma$ is already contained in $\Phi$ [Eq.~\eqref{eq:duffing}
below], and $\Gamma_0$ stands only for additional dephasing channels; at weak anharmonicity $\Phi_{\rm A}\to\ee^{-\Gamma t}$, so that $\Gamma$ and
$\Gamma_0$ are then not separately identifiable. Throughout, $\Gamma_0$ and the parameters of the slow dynamics are
taken as temperature independent within a window; Sec.~\ref{sec:robust} tests this assumption.

\subsection{Regime of validity}
\label{sec:regime}

The models are classical in different degrees, and the distinction matters for Raman bands.
\begin{itemize}
\item In K, X and G the high-frequency mode enters only through the frequency of its $0\to1$ transition, which is
modulated by slow coordinates. This is the standard pure-dephasing picture and holds also when $\hbar\omega_h\gg k_BT$.
The slow coordinates must be classical: $k_BT\gg\hbar\Omega$ for the low-frequency mode and, likewise, for the bath
modes that make up $\zeta$. Under this condition the thermal law $\langle q^{2}\rangle=k_BT/\Omega^{2}$ holds; at lower
temperature it is replaced by $\langle q^{2}\rangle=(\hbar/2\Omega)\coth(\hbar\Omega/2k_BT)$, and the exchange
literature uses activated rates~\cite{Harris1977,Shelby1979}, a regime not treated here.
\item Model A requires a thermally populated high mode, $k_BT\gtrsim\hbar\omega_h$, because the frequency depends on
its own fluctuating amplitude with $\langle|u|^{2}\rangle\propto T$. It therefore applies to low-frequency Raman
bands and to nanomechanical resonators~\cite{ZhangDykman2015,Maillet2017}, not to molecular or optical-phonon bands
with $\hbar\omega_h\gg k_BT$, for which the classical form overestimates intrinsic anharmonic dephasing by orders of
magnitude.
\item Temperature-dependent overall factors, such as the Stokes factor $n(\omega_h)+1$ or a change in Raman
intensity, cancel because each spectrum is normalized (Sec.~\ref{sec:stats}). Static inhomogeneous broadening with
a Gaussian distribution of width $\sigma_{\rm inh}$ multiplies $\Phi$ by $\ee^{-\sigma_{\rm inh}^{2}t^{2}/2}$ and enters
exactly like the instrument function.
\end{itemize}

\subsection{Four models}

We use units $m=k_B=1$ for the low-frequency mode; $\hbar$ does not appear in the classical dynamics. Frequencies and rates are given in units of $\Omega$, or in cm$^{-1}$ for physical values. Roman subscripts K, X, A and G label models.

\paragraph*{(K) Linear Kubo modulation.} $\delta\omega=a\zeta+sT$, where $sT$ is a phenomenological thermal shift
and $\zeta$ is an OU process~\cite{Uhlenbeck1930},
\begin{equation}
\dd\zeta=-\frac{\zeta}{\tau}\dd t+\sqrt{\frac{2\sigma_\zeta^{2}}{\tau}}\,\dd W,\qquad
\langle\zeta(t)\zeta(0)\rangle=\sigma_\zeta^{2}\ee^{-|t|/\tau},
\label{eq:OU}
\end{equation}
with $\sigma_\zeta^{2}\propto T$. We write $\Delta^{2}=a^{2}\sigma_\zeta^{2}\equiv DT$.

\paragraph*{(X) Quadratic exchange coupling.} $\delta\omega=g\,q^{2}$, with $q$ an underdamped Brownian
oscillator,
\begin{equation}
\ddot q+\gamma\dot q+\Omega^{2}q=\xi(t),\qquad \langle\xi(t)\xi(t')\rangle=2\gamma T\,\delta(t-t').
\label{eq:langevin}
\end{equation}
Its stationary correlation function is
\begin{equation}
C_q(t)=\frac{T}{\Omega^{2}}\,\ee^{-\gamma|t|/2}\left[\cos\omega_1t+\frac{\gamma}{2\omega_1}\sin\omega_1|t|\right],
\label{eq:Cq}
\end{equation}
with $\omega_1^{2}=\Omega^{2}-\gamma^{2}/4$. We define the crossover temperature and the spectral Kubo number of this
model,
\begin{equation}
T^{*}=\frac{\Omega^{2}\gamma}{4g},\qquad \Xi=\frac{4gT}{\Omega^{2}\gamma}=\frac{T}{T^{*}}=\frac{4\Delta_{\rm ex}}{\gamma},
\label{eq:Tstar}
\end{equation}
where $\Delta_{\rm ex}=g\langle q^{2}\rangle=gT/\Omega^{2}$ is the exchange contribution to the thermal shift. The last
form of Eq.~\eqref{eq:Tstar} gives $\Xi$ in measurable quantities: at $T=T^{*}$ the exchange shift equals a quarter of the
damping rate of the low-frequency mode. Because only $gT$ enters (Proposition~\ref{prop:scaling}), the results below,
expressed through $T/T^{*}$, hold for any $g$; what fixes the physical temperatures is the choice of $T^{*}$. The classical
treatment of $q$ then requires $k_BT\gg\hbar\Omega$ at the coldest spectrum of a series, and Table~\ref{tab:units} translates
this condition into physical units. We use $k_BT_{\min}/\hbar\Omega\ge2$ as the working criterion, at which the quantum variance
$\langle q^{2}\rangle$ exceeds the classical one by 2\%, and $k_BT_{\min}/\hbar\Omega\ge1$ as the outer limit, at which the
excess reaches 8\%. For a series starting at $0.25\,T^{*}$, the working criterion requires $\Omega\lesssim26~\mathrm{cm^{-1}}$ if
$T^{*}=300$~K and $\Omega\lesssim9~\mathrm{cm^{-1}}$ if $T^{*}=100$~K. The classical results therefore concern
low-frequency (intermolecular, librational or acoustic) modes and nanomechanical resonators, and the strongly coupled
windows ($T_{\max}\ge2\,T^{*}$) are reachable within the classical regime only for the lowest frequencies. As an
illustration inside this regime, $\Omega=20~\mathrm{cm^{-1}}$ and $\gamma=4~\mathrm{cm^{-1}}$ ($\gamma/\Omega=0.2$) give $\Xi=1$ for an exchange
shift of $1~\mathrm{cm^{-1}}$.

\begin{table*}[t]
\caption{Physical units for the dimensionless series. $\gamma$ for the three damping ratios of Fig.~\ref{fig:map}; classical
parameter $k_BT_{\min}/\hbar\Omega$ at the coldest spectrum ($T_{\min}=0.25\,T^{*}$) for $T^{*}=300$~K and 100~K; and ratio of the
quantum to the classical variance, $(x/2)\coth(x/2)$ with $x=\hbar\Omega/k_BT_{\min}$, for $T^{*}=300$~K.}
\label{tab:units}
\begin{ruledtabular}
\begin{tabular}{rrrrccc}
$\Omega$ & \multicolumn{3}{c}{$\gamma$ (cm$^{-1}$) at $\gamma/\Omega=$} & \multicolumn{2}{c}{$k_BT_{\min}/\hbar\Omega$} & variance\\
(cm$^{-1}$) & 0.05 & 0.2 & 1 & $T^{*}=300$~K & $T^{*}=100$~K & ratio\\
\hline
10 & 0.5 & 2 & 10 & 5.2 & 1.7 & 1.003\\
20 & 1 & 4 & 20 & 2.6 & 0.87 & 1.012\\
50 & 2.5 & 10 & 50 & 1.04 & 0.35 & 1.08\\
100 & 5 & 20 & 100 & 0.52 & 0.17 & 1.29\\
150 & 7.5 & 30 & 150 & 0.35 & 0.12 & 1.61\\
\end{tabular}
\end{ruledtabular}
\end{table*}

\paragraph*{(A) Intrinsic anharmonicity.} In the rotating frame, the slow amplitude obeys the classical Duffing
equation with amplitude damping $\Gamma$ (due to $H_{hB}$) and thermal noise~\cite{Dykman1971,Dykman1980},
\begin{equation}
\dd u=\bigl(-\Gamma+\ii g_{\rm A}|u|^{2}\bigr)u\,\dd t+\sqrt{2\Gamma s}\,\dd W_c,
\label{eq:duffing}
\end{equation}
with $\langle|u|^{2}\rangle=2s=T/(2\mu_h\omega_h^{2})$ and $\dd W_c=\dd W_1+\ii \,\dd W_2$.

\paragraph*{(G) Exchange coupling with memory.} The low-frequency mode obeys the generalized Langevin equation
\begin{subequations}
\label{eq:gle}
\begin{align}
&\ddot q+\int_0^t \mathcal{K}(t-t')\,\dot q(t')\,\dd t'+\Omega^{2}q=\xi(t),\\
&\langle\xi(t)\xi(t')\rangle=T\,\mathcal{K}(|t-t'|),
\end{align}
\end{subequations}
with the power-law (fractional) kernel~\cite{KouXie2004}
\begin{equation}
\mathcal{K}(t)=\frac{\gamma_\alpha\,t^{-\alpha}}{\Gamma(1-\alpha)},\qquad 0<\alpha<1 ,
\label{eq:frac}
\end{equation}
where $\Gamma(\cdot)$ is the gamma function. We use Eq.~\eqref{eq:frac} as a representative long-memory kernel, not as
a model of a particular material.

\section{Exact representation}
\label{sec:exact}

\subsection{Gaussian--quadratic functionals}

Let $\bm{x}\in\mathbb{R}^{n}$ be a stationary multivariate OU process,
\begin{equation}
\dd\bm{x}=A\bm{x}\,\dd t+B\,\dd\bm{W},
\label{eq:mOU}
\end{equation}
with $Q\equiv BB^{\T}$ and covariance $\Sigma=\langle\bm{x}\bm{x}^{\T}\rangle$ given by $A\Sigma+\Sigma A^{\T}+Q=0$, and
consider a Gaussian--quadratic (GQ) frequency modulation
\begin{equation}
\delta\omega(t)=\bm{b}^{\T}\bm{x}(t)+\bm{x}(t)^{\T}M\,\bm{x}(t).
\label{eq:GQ}
\end{equation}

\begin{theorem}[Riccati representation]
\label{thm:riccati}
Let the complex symmetric matrix $P(t)$, the vector $\bm{r}(t)$, and the scalar $c(t)$ solve
\begin{subequations}
\label{eq:riccati}
\begin{align}
\dot P&=A^{\T}P+PA-2PQP-\ii M,\label{eq:riccatiP}\\
\dot{\bm r}&=A^{\T}\bm{r}-2PQ\,\bm{r}-\ii \bm{b},\label{eq:riccatir}\\
\dot c&=\tr(QP)-\tfrac12\bm{r}^{\T}Q\bm{r},\label{eq:riccatic}
\end{align}
\end{subequations}
with $P(0)=0$, $\bm{r}(0)=0$, $c(0)=0$. Then, while $I+2\Sigma P$ is invertible,
\begin{equation}
\Phi(t)=\frac{\exp\!\bigl[\tfrac12\bm{r}^{\T}(\Sigma^{-1}+2P)^{-1}\bm{r}-c\bigr]}{\bigl[\det(I+2\Sigma P)\bigr]^{1/2}} .
\label{eq:phi}
\end{equation}
\end{theorem}

The theorem restates classical results on quadratic functionals of Gaussian processes~\cite{CameronMartin1945,Siegert1958,BrycDembo1997} in a form suited to
computation. The proof (Appendix~\ref{app:riccati}) uses the Feynman--Kac equation and a Gaussian ansatz. The matrix Riccati
equation~\eqref{eq:riccatiP} is linearized by $P=VU^{-1}$, with
\begin{equation}
\frac{\dd}{\dd t}\begin{pmatrix}U\\ V\end{pmatrix}=\mathcal{H}\begin{pmatrix}U\\ V\end{pmatrix},\qquad
\mathcal{H}=\begin{pmatrix}-A&2Q\\-\ii M&A^{\T}\end{pmatrix},
\label{eq:hamilton}
\end{equation}
$U(0)=I$ and $V(0)=0$. Since $\tr(QP)=\tfrac12\frac{\dd}{\dd t}\ln\det U+\tfrac12\tr A$, for $\bm{b}=0$
\begin{equation}
\Phi(t)=\ee^{-t\,\tr A/2}\,\bigl[\det\bigl(U(t)+2\Sigma V(t)\bigr)\bigr]^{-1/2},
\label{eq:phiH}
\end{equation}
where $(U,V)$ follows from the matrix exponential $\ee^{\mathcal{H}t}$. For $n=2$, the Cauchy--Binet formula reduces the
determinant to a sum of six exponentials $\exp[(\epsilon_k+\epsilon_l)t]$ over pairs of eigenvalues of
$\mathcal{H}$, which gives a closed form for the exchange model; for larger $n$, Eq.~\eqref{eq:hamilton} is
propagated in steps with $P$ renormalized at each step. Three consequences are used below.

\emph{Purely quadratic modulation.} For $\bm{b}=0$, Eq.~\eqref{eq:phi} is equivalent to the Fredholm determinant
\begin{equation}
\Phi(t)=\det\bigl(I-2\ii g\,C_t\bigr)^{-1/2},
\label{eq:fredholm}
\end{equation}
where $C_t$ is the covariance operator of $q$ restricted to $[0,t]$ and $\Tr$ below is the operator trace ($\tr$ is that of a matrix). Expanding the logarithm gives the
cumulants of the accumulated phase $\varphi(t)=\int_0^t\delta\omega\,\dd s$,
\begin{equation}
\ln\Phi=\sum_{n\ge1}\frac{\ii^{n}}{n!}\kappa_n(t),\qquad \kappa_n(t)=2^{n-1}(n-1)!\,g^{n}\,\Tr\,C_t^{\,n}.
\label{eq:cumulants}
\end{equation}
For $t\to\infty$ the real part of $-\ln\Phi/t$ tends to the Nitzan--Persson rate~\cite{NitzanPersson1985}
\begin{equation}
\Gamma_\infty=\frac{1}{8\pi}\int_{-\infty}^{\infty}\ln\!\bigl[1+4g^{2}S_q(\omega)^{2}\bigr]\,\dd\omega,
\label{eq:NP}
\end{equation}
with $S_q(\omega)=\int C_q(t)\,\ee^{\ii \omega t}\dd t$, which is the classical limit of the Skinner--Hsu
result~\cite{SkinnerHsu1986}.

\emph{Mixed modulation.} For independent linear and quadratic parts, $\bm{x}=(\zeta,q,\dot q)$ with block-diagonal $A$
and $Q$, the representation factorizes, $\Phi=\Phi_{\rm K}\Phi_{\rm X}$; correlated mixtures ($\delta\omega=aq+gq^{2}$) are handled by the
full Eq.~\eqref{eq:riccati}.

\emph{Parameter derivatives.} Differentiating Eqs.~\eqref{eq:riccati} with respect to a parameter $\theta_a$ gives
the tangent (sensitivity) equations; for $\bm{b}=0$ and $S_a\equiv\partial_aP$,
\begin{align}
\dot S_a&=\partial_aA^{\T}P+P\,\partial_aA+A^{\T}S_a+S_aA\nonumber\\
&\quad-2\bigl(S_aQP+P\,\partial_aQ\,P+PQS_a\bigr)-\ii \,\partial_aM,\label{eq:sens}\\
\partial_a\dot c&=\tr\bigl(\partial_aQ\,P+QS_a\bigr),\\
\partial_a\ln\Phi&=-\tfrac12\tr\!\left[(I+2\Sigma P)^{-1}\bigl(2\,\partial_a\Sigma\,P+2\Sigma S_a\bigr)\right]-\partial_ac .
\label{eq:dlnphi}
\end{align}

\subsection{The four models in this representation}

The models enter the representation at three different levels, which we keep separate.

\paragraph*{Exact GQ functionals: Kubo and exchange.} For K, $\bm{x}=\zeta$, $A=-1/\tau$, $Q=2\sigma_\zeta^{2}/\tau$,
$\bm{b}=a$ and $M=0$. Equation~\eqref{eq:riccatiP} gives $P\equiv0$ and Eq.~\eqref{eq:riccatir} gives
$r=-\ii a\tau(1-\ee^{-t/\tau})$. Inserting in Eqs.~\eqref{eq:riccatic} and \eqref{eq:phi} yields the Kubo result
\begin{equation}
\Phi_{\rm K}(t)=\exp\!\left[\ii sTt-DT\,\tau^{2}\!\left(\ee^{-t/\tau}-1+\frac{t}{\tau}\right)\right].
\label{eq:PhiK}
\end{equation}
For X, $\bm{x}=(q,\dot q)$,
\begin{subequations}
\label{eq:AQSigmaX}
\begin{gather}
A=\begin{pmatrix}0&1\\-\Omega^{2}&-\gamma\end{pmatrix},\qquad
Q=\begin{pmatrix}0&0\\0&2\gamma T\end{pmatrix},\\
\Sigma=\begin{pmatrix}T/\Omega^{2}&0\\0&T\end{pmatrix},
\end{gather}
\end{subequations}
$\bm{b}=0$ and $M=g\,\bm{e}_1\bm{e}_1^{\T}$; Eq.~\eqref{eq:phiH} is evaluated in closed form.

\paragraph*{Exact reduction: anharmonicity.} The nonlinear Eq.~\eqref{eq:duffing} is not a GQ process. The following
lemma (Appendix~\ref{app:duffing}) maps it exactly onto a GQ functional of an OU process multiplied by a linear
prefactor.
\begin{lemma}[Envelope transformation]
\label{lem:envelope}
Let $v$ be the complex OU process $\dd v=-\Gamma v\,\dd t+\sqrt{2\Gamma s}\,\dd\tilde W_c$ and
$\theta(t)=g_{\rm A}\int_0^t|v(t')|^{2}\dd t'$. Then $u=v\,\ee^{\ii \theta}$ has the law of the solution of
Eq.~\eqref{eq:duffing} with $u(0)=v(0)$, and
\begin{equation}
\langle u(t)u^{*}(0)\rangle=\Bigl\langle v(t)v^{*}(0)\,\ee^{\ii g_{\rm A}\int_0^t|v|^{2}}\Bigr\rangle .
\label{eq:lemma}
\end{equation}
\end{lemma}
The prefactor $v(t)v^{*}(0)$ lies outside Theorem~\ref{thm:riccati}; it is handled by the extended ansatz of
Appendix~\ref{app:duffing} (equivalently, by differentiating a GQ functional with respect to a source $\bm{b}$). The
result is
\begin{equation}
\Phi_{\rm A}(t)=\frac{\ee^{\Gamma t}}{\psi(t)^{2}},\quad
\psi(t)=\cosh \varpi t+\frac{\Gamma(1-2\ii \alpha_{\rm A})}{\varpi}\sinh \varpi t,
\label{eq:DK}
\end{equation}
\begin{equation}
\varpi=\Gamma(1-4\ii \alpha_{\rm A})^{1/2},\qquad \alpha_{\rm A}=\frac{g_{\rm A}s}{\Gamma}=\frac{3\beta_4T}{8\mu_h^{2}\omega_h^{3}\Gamma},
\label{eq:DKpar}
\end{equation}
which is the Dykman--Krivoglaz result~\cite{Dykman1980}. To first order in $\alpha_{\rm A}$, $\Phi_{\rm A}\simeq\exp[-\Gamma t+4\ii \alpha_{\rm A}\Gamma t]$;
the shift $4\alpha_{\rm A}\Gamma=2g_{\rm A}\langle|u|^{2}\rangle$ is twice the mean-field value because the correlation function is
weighted by the intensity $|u|^{2}$.

\paragraph*{Approximate embedding: memory.} The GLE~\eqref{eq:gle} becomes Markovian in an extended space when
$\mathcal{K}$ is a sum of exponentials, $\mathcal{K}(t)\simeq\sum_kc_k\ee^{-s_kt}$:
\begin{subequations}
\label{eq:embed}
\begin{align}
\dot q&=p,\\
\dot p&=-\Omega^{2}q-\gamma_\infty p+\sum_kz_k+\eta_0(t),\\
\dot z_k&=-s_kz_k-c_k\,p+\eta_k(t),
\end{align}
\end{subequations}
with independent white noises $\langle\eta_0\eta_0\rangle=2\gamma_\infty T\,\delta$ and
$\langle\eta_k\eta_k\rangle=2c_ks_kT\,\delta$, which enforce the fluctuation--dissipation theorem. The representation is
exact for the embedded model; the embedded model approximates the fractional kernel~\eqref{eq:frac} through the
Prony sum of Appendix~\ref{app:prony}, whose convergence in $\Phi$, in the divergences and in $N^{*}$ is tested in
Sec.~\ref{sec:memory}.

\subsection{Numerical validation}

Table~\ref{tab:validation} lists the checks. The Hamiltonian form~\eqref{eq:phiH} and the direct integration of
Eqs.~\eqref{eq:riccati} are independent implementations; the discretized Fredholm determinant~\eqref{eq:fredholm} and
the Monte Carlo averages do not use the Riccati equations at all.

\begin{table}[t]
\caption{Validation of the exact representation. ``Max.\ deviation'' is the largest absolute difference in $\Phi(t)$ unless
stated otherwise.}
\label{tab:validation}
\begin{ruledtabular}
\begin{tabular}{lll}
Test & Reference & Max.\ deviation\\
\hline
Eq.~\eqref{eq:phiH}, X & Eqs.~\eqref{eq:riccati}, ODE & $7.6\times10^{-13}$\\
Eq.~\eqref{eq:phiH}, X & Eq.~\eqref{eq:fredholm}, $n=1600$ & $2.2\times10^{-7}$\footnotemark[1]\\
$\bm{b}\neq0$, $M=0$ & Eq.~\eqref{eq:PhiK} & $2.7\times10^{-11}$\\
$\delta\omega=aq+gq^{2}$ & Monte Carlo & $2.5\times10^{-3}$\footnotemark[2]\\
Eq.~\eqref{eq:dlnphi} & finite diff. & $1.3\times10^{-10}$\footnotemark[3]\\
Eq.~\eqref{eq:DK} & Riccati, Eq.~\eqref{eq:lemma} & $1.1\times10^{-12}$\\
Eq.~\eqref{eq:DK} & Monte Carlo & $1.4\times10^{-2}$\footnotemark[4]\\
Eq.~\eqref{eq:embed}, lumped & Eq.~\eqref{eq:phiH}, X & $1.1\times10^{-13}$\\
\end{tabular}
\end{ruledtabular}
\footnotetext[1]{Midpoint quadrature at $t=50$; the error decreases as $n^{-2}$ with the number of nodes $n$.}
\footnotetext[2]{$4\times10^{4}$ trajectories; standard error $5\times10^{-3}$.}
\footnotetext[3]{Relative deviation.}
\footnotetext[4]{Monte Carlo of Eq.~\eqref{eq:duffing}; within three standard errors ($5\times10^{-3}$).}
\end{table}

\section{Thermal scaling of the cumulants}
\label{sec:scaling}

The representation of Sec.~\ref{sec:exact} makes the line shapes computable. The following result explains why they can be told
apart, and the rest of the paper rests on it.

\begin{proposition}[Thermal scaling]
\label{prop:scaling}
Assume that the linear dynamics ($A$) is temperature independent and that the noise obeys the fluctuation--dissipation
theorem with classical equipartition, $\Sigma=T\,\Sigma_1$ and $Q=T\,Q_1$. Then the cumulants of the accumulated phase
$\varphi(t)$, including the mean $\kappa_1$, satisfy
\begin{align}
\text{K:}&\quad \kappa_1\propto T,\quad\kappa_2\propto T,\quad \kappa_{n\ge3}=0,\label{eq:scalingK}\\
\text{X, A:}&\quad \kappa_n(t;T,g)=\kappa_n(t;1,gT)\;\Rightarrow\;\kappa_n\propto T^{n},\label{eq:scalingX}
\end{align}
with $g_{\rm A}$ in place of $g$ for A. For a mixed modulation $\bm{b}^{\T}\bm{x}+\bm{x}^{\T}M\bm{x}$, $\kappa_n$ is a polynomial
in $T$ whose terms scale as $|\bm{b}|^{2k}\|M\|^{l}T^{k+l}$ with $2k+l=n$.
\end{proposition}

\begin{proof}
Write $\bm{x}=\sqrt{T}\,\bm{y}$, where $\bm{y}$ has covariance $\Sigma_1$ and noise $Q_1$, both independent of $T$.
Then $\bm{b}^{\T}\bm{x}=\sqrt{T}\,\bm{b}^{\T}\bm{y}$ and $\bm{x}^{\T}M\bm{x}=T\,\bm{y}^{\T}M\bm{y}$, so that a cumulant of order $n$
collects $2k$ linear factors and $l$ quadratic factors with $2k+l=n$. For K the modulation is Gaussian and $\kappa_{n\ge3}=0$; its mean is the
phenomenological shift $sT$. For A the same rescaling applies to $v$ in Lemma~\ref{lem:envelope}.
\end{proof}

Three consequences are used below.

(i) \emph{One control parameter.} For X the spectra of a series with fixed ratios $T_j/T^{*}$ are independent of $g$, because
only the product $gT$ enters. The thresholds of this paper can therefore be read for any coupling once $T^{*}$ is known.

(ii) \emph{The second cumulant already differs.} At weak coupling the exchange modulation becomes a Gaussian process with
correlation function
\begin{equation}
C_{\delta\omega}(t)=2g^{2}C_q(t)^{2}\propto T^{2}
\label{eq:Cdw}
\end{equation}
(by Isserlis' theorem), so that it does not belong to the Kubo family, whose $\kappa_2\propto T$. Only a temperature series
can test this law.

(iii) \emph{The third cumulant is out of reach of any Kubo model.} At a single temperature the Kubo parameters $s$, $D$ and
$\tau$ can absorb the mean and most of the second cumulant of an exchange band. They cannot produce $\kappa_3$, which
enters $\ln\Phi$ with an imaginary coefficient and makes the line asymmetric. From Eq.~\eqref{eq:cumulants}, $\kappa_n/\kappa_2\propto(gT)^{n-2}$, that is,
$(T/T^{*})^{n-2}$ at fixed $\gamma/\Omega$ and fixed $\gamma t$. The weight of what a Kubo band
cannot reproduce is thus set by the largest $T/T^{*}$ in the data. Section~\ref{sec:controls} confirms this
numerically.

The proposition relies on temperature-independent dynamics. Anharmonic decay in solids, for instance, gives widths of the form
$a_1T+a_2T^{2}$ at high temperature~\cite{Balkanski1983,Menendez1984}, which a quadratic thermal law alone cannot separate
from exchange broadening.

\section{Fisher information and count thresholds}
\label{sec:stats}

\subsection{Likelihood and Fisher information}

A temperature series consists of spectra at temperatures $T_1,\dots,T_m$, with Poisson counts $n_{jk}$ in
frequency bins $\omega_k$. Conditioned on the total $N_j=\sum_kn_{jk}$ of spectrum $j$, the counts are
multinomial with probabilities
\begin{equation}
p_{jk}(\theta)=\frac{(R*I)(\omega_k;T_j,\theta)}{\sum_{k'}(R*I)(\omega_{k'};T_j,\theta)},
\label{eq:pjk}
\end{equation}
where $R$ is a Gaussian instrument function of known width $\sigma_R$ (the factor $\ee^{-\sigma_R^{2}t^{2}/2}$ in
Eq.~\eqref{eq:I}). Normalization removes any temperature-dependent overall intensity. The log-likelihood and the
Fisher information are
\begin{subequations}
\label{eq:fisher}
\begin{align}
\ell(\theta)&=\sum_{j,k}n_{jk}\ln p_{jk}(\theta),\\
F_{ab}&=\sum_jN_j\sum_k\frac{\partial_ap_{jk}\,\partial_bp_{jk}}{p_{jk}},
\end{align}
\end{subequations}
and the Cram\'er--Rao bound reads $\mathrm{Cov}(\hat\theta)\ge F^{-1}$.

\subsection{Misspecified models and the count threshold}
\label{sec:threshold}

When data generated by model X are fitted by a different model M, the maximum-likelihood estimator converges to
the pseudo-true parameters~\cite{White1982}
\begin{subequations}
\label{eq:pseudo}
\begin{align}
\theta^{*}_{\rm M}&=\arg\min_{\theta}\sum_jN_j\,\KL\bigl(p_{{\rm X},j}\Vert p_{{\rm M},j}(\theta)\bigr),\\
\KL(p\Vert q)&=\sum_kp_k\ln\frac{p_k}{q_k}.
\end{align}
\end{subequations}
To leading order the log-likelihood ratio has mean
\begin{equation}
E[2\ln\Lambda]=2\sum_jN_j\,\KL\bigl(p_{{\rm X},j}\Vert p_{{\rm M}^{*},j}\bigr)
\label{eq:LR}
\end{equation}
and a variance of the same order~\cite{Vuong1989}. We define the count threshold $N^{*}$ as the number of counts per
spectrum (equal for all spectra) at which this mean reaches 10,
\begin{equation}
N^{*}=\frac{5}{\sum_j\KL\bigl(p_{{\rm X},j}\Vert p_{{\rm M}^{*},j}\bigr)} .
\label{eq:Nstar}
\end{equation}

\subsection{Evidence scale and relation to the BIC}
\label{sec:evidence}

The value 10 is taken from the scale of Kass and Raftery~\cite{KassRaftery1995} for twice the logarithm of the Bayes factor, on
which $2$--$6$ is ``positive,'' $6$--$10$ ``strong'' and more than 10 ``very strong'' evidence. The Bayesian
information criterion (BIC)~\cite{Schwarz1978} approximates that quantity by
\begin{equation}
2\ln B_{\rm XM}\simeq 2\ln\Lambda-(d_{\rm X}-d_{\rm M})\ln N_{\rm tot},
\label{eq:BIC}
\end{equation}
where $d$ is the number of parameters and $N_{\rm tot}=mN$ the total number of counts. Three cases occur in this paper.

(a) \emph{Equal numbers of parameters.} For K and A against X, $d_{\rm M}=d_{\rm X}=4$, the penalty vanishes, and choosing the lower BIC
is the same as choosing the larger likelihood. $N^{*}$ is then the number of counts at which the \emph{expected} evidence reaches ``very strong,'' and any other
level $\eta$ of the scale is reached at $\eta N^{*}/10$ (``positive'' from $N^{*}/5$, ``strong'' from $3N^{*}/5$).

(b) \emph{Competitor with more parameters.} For the Kubo model with a temperature-dependent correlation time, $d_{\rm M}=5$ and the
penalty favors the true model. The threshold solves $2N\sum_j\KL+\ln(mN)=10$, and Eq.~\eqref{eq:Nstar} overestimates the counts
that BIC needs. In weak windows the penalty alone reaches 10, at $mN=\ee^{10}\approx2.2\times10^{4}$: there BIC prefers the
smaller model for parsimony, without the data discriminating.

(c) \emph{True model with more parameters.} For the memory model of Sec.~\ref{sec:memory} the penalty acts against the truth, and we
solve $2N\sum_j\KL-(d_{\rm true}-d_{\rm M})\ln(mN)=10$.

Because the mean and the variance of $2\ln\Lambda$ are of the same order, reaching an expected value of 10 does not
mean that a given data set reaches it. $N^{*}$ is a scale for the signal and carries no significance level by
itself; the selection probabilities at $N=N^{*}$ come from the Monte Carlo calibration of Sec.~\ref{sec:mc}.

\subsection{Numerical protocol}

We fix $\Omega=1$, $g=0.05$ and $\Gamma_0=0.02$, and, unless stated, use five equally spaced temperatures from
$0.25\,T^{*}$ to $T_{\max}$. Correlation functions are sampled with step $\Delta t=0.05$ up to $t_{\max}=12/\Gamma_0$,
zero padded to $2^{15}$ points and Fourier transformed, which gives frequency bins of width
$\Delta\omega=3.8\times10^{-3}$. The frequency window is the union, over the spectra of the series, of the ranges
where the band exceeds $10^{-4}$ of its maximum, widened by $10\,\Gamma_0$ on each side; it is computed from the
generating model and is the same for all fitted models. Positive parameters are fitted in logarithmic form.
Competing models are fitted to all spectra simultaneously by minimizing Eq.~\eqref{eq:pseudo} with L-BFGS-B
(relative tolerance $10^{-15}$) followed by Nelder--Mead polishing (absolute tolerance $10^{-17}$ in the objective),
from five starting points for K (peak position and width of the data, with $\tau\in\{0.3,1,3,10,30\}$) and two for X
(the generating values and a perturbed point). The scripts, with fixed random seeds, are archived with a version number in Ref.~\cite{Zenodo}.

\section{Thresholds and the origin of the information}
\label{sec:results}

\subsection{Exchange line shapes are not a Kubo family}

\begin{figure}[t]
\includegraphics[width=\columnwidth]{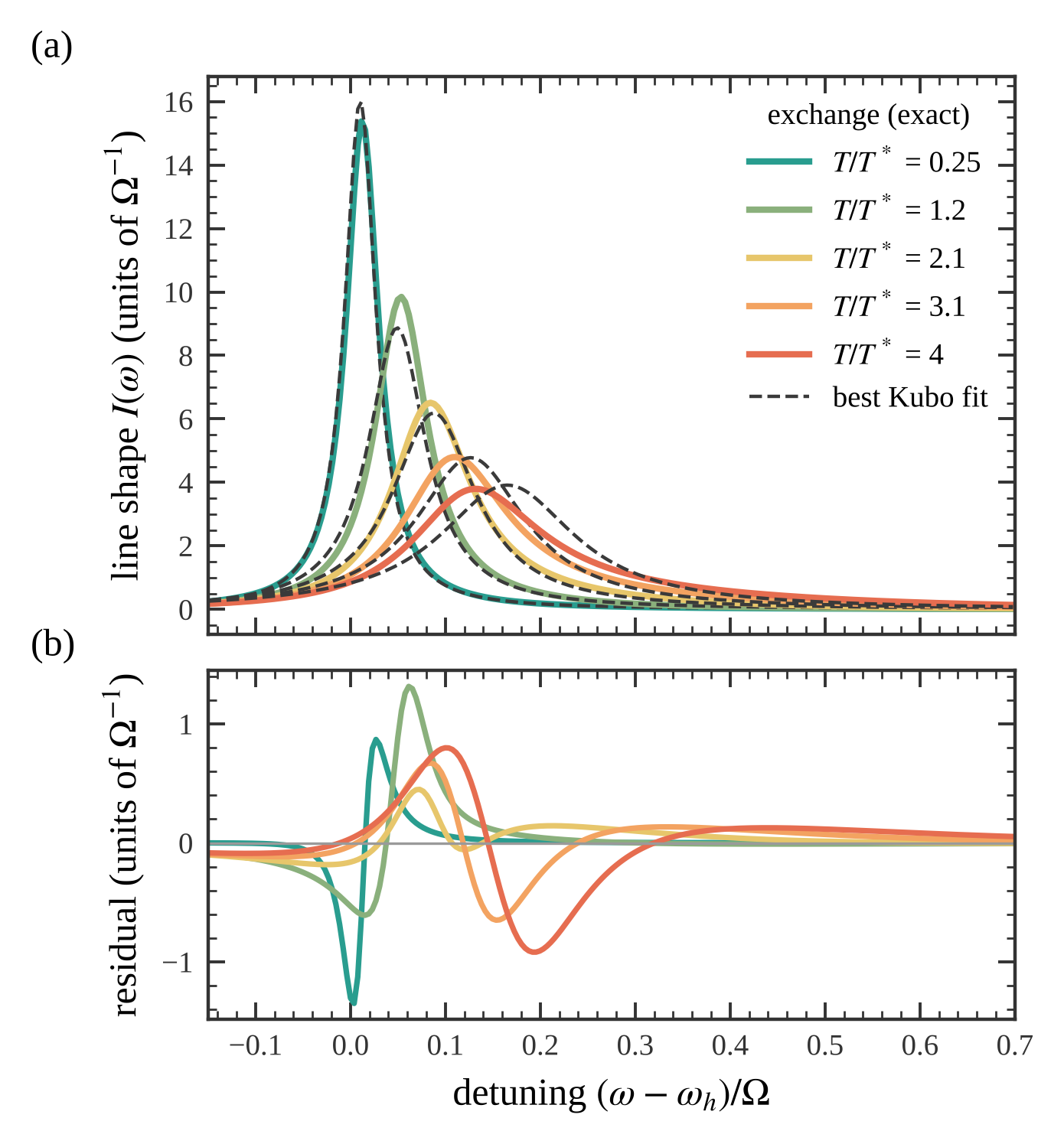}
\caption{(a) Exact exchange line shapes at $T/T^{*}=0.25$ to 4 (solid; $\gamma/\Omega=0.2$, $g=0.05\,\Omega^{3}$,
$\Gamma_0=0.02\,\Omega$, with $m=k_B=1$) and the Kubo model, Eq.~\eqref{eq:PhiK} (dashed), fitted jointly to the five spectra by
minimizing the summed Kullback--Leibler divergence, Eq.~\eqref{eq:pseudo}. (b) Residual, exact minus
fitted line shape, in the same units and colors.}
\label{fig:lines}
\end{figure}

Figure~\ref{fig:lines}(a) shows exact exchange line shapes for $\gamma/\Omega=0.2$ between $0.25\,T^{*}$ and
$4\,T^{*}$ together with the best Kubo fit to the whole series. Each band is a nearly Lorentzian peak, yet no
single set of Kubo parameters follows the thermal evolution. The residuals [Fig.~\ref{fig:lines}(b)] change sign across the peak, as expected from the odd
cumulant $\kappa_3$ that the Kubo model lacks and from the wrong thermal law of $\kappa_2$ (Sec.~\ref{sec:scaling}). The summed divergence is $0.085$ (from $0.0032$ to $0.036$ per
spectrum), which by Eq.~\eqref{eq:Nstar} corresponds to $N^{*}\approx59$ counts per spectrum.

\subsection{Count thresholds for five-point series}
\label{sec:maps}

\begin{figure*}[t]
\includegraphics[width=\textwidth]{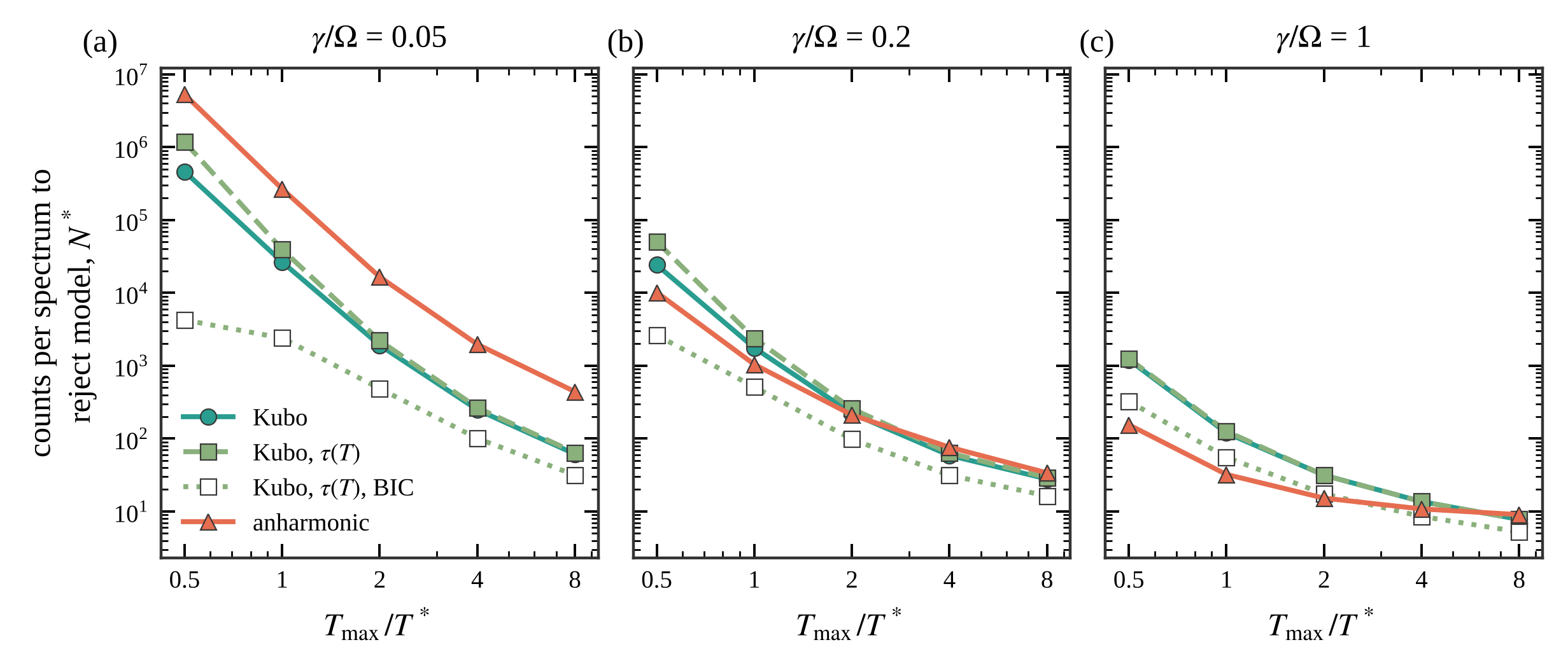}
\caption{Count threshold $N^{*}$, Eq.~\eqref{eq:Nstar}, at which exchange-model data reject the Kubo model with
fixed $\tau$ (circles), with Arrhenius $\tau(T)$ (squares), and the anharmonic Dykman--Krivoglaz form,
Eq.~\eqref{eq:DK} (triangles), versus the hottest temperature of a five-point series starting at $0.25\,T^{*}$
($g=0.05\,\Omega^{3}$, $\Gamma_0=0.02\,\Omega$). (a)--(c) $\gamma/\Omega=0.05,0.2,1$. Filled squares use Eq.~\eqref{eq:Nstar}; open squares
include the BIC penalty for the extra parameter of the Arrhenius model (Sec.~\ref{sec:evidence}), which favors exchange, so that
the threshold solves $2N\sum_j\KL+\ln(mN)=10$. In weak windows the open squares stay below
$\ee^{10}/m\approx4.4\times10^{3}$, where the penalty alone reaches 10: there the penalty sets the verdict.}
\label{fig:map}
\end{figure*}

Figure~\ref{fig:map} shows $N^{*}$ for rejecting three competitors of the exchange model with five temperatures from
$0.25\,T^{*}$ to $T_{\max}$. Between $T_{\max}=0.5\,T^{*}$ and $8\,T^{*}$, $N^{*}$ falls by 2.2 to 4.3 decades depending
on model and damping. By Proposition~\ref{prop:scaling} these thresholds do not depend on $g$ at fixed $T_j/T^{*}$; we
checked this numerically for $g=0.025$, $0.05$ and $0.1$ (identical $N^{*}$ to ten digits). They do depend on the
background width: at $\gamma/\Omega=0.2$ and $T_{\max}=T^{*}$, $N^{*}$ is $137$, $1.76\times10^{3}$ and
$2.2\times10^{4}$ for $\Gamma_0=0.005$, $0.02$ and $0.08$ (at $T_{\max}=4\,T^{*}$: $17$, $59$ and $250$). Because $g$
and $\Gamma_0$ are fixed in Fig.~\ref{fig:map}, the three panels differ in $\Gamma_0/\gamma$ ($0.4$, $0.1$ and $0.02$) as
well as in $\gamma/\Omega$, and the comparison between panels mixes the two effects.

An Arrhenius correlation time, $\tau(T)=\tau_0\exp[\eta\,(T_{\rm ref}/T-1)]$, adds little: its divergence is
$0.39$--$0.48$ of that of the fixed-$\tau$ model only in the narrowest windows with $\gamma/\Omega\le0.2$, and
$0.86$--$1.00$ for $T_{\max}\ge2\,T^{*}$. The anharmonic form imitates exchange 7 to 11 times better than the Kubo model
for a weakly damped low-frequency mode ($\gamma/\Omega=0.05$); for $\gamma/\Omega=1$ it is the easiest competitor to reject at
narrow windows ($N^{*}=155$ versus $1.2\times10^{3}$ at $0.5\,T^{*}$). A Gaussian instrument (or static inhomogeneous
broadening) of known width $\sigma_R=\Gamma_0/2$ raises $N^{*}$ by at most 15\%.

\subsection{Coupling strength, not window width, sets the information}
\label{sec:controls}

\begin{figure*}[t]
\includegraphics[width=\textwidth]{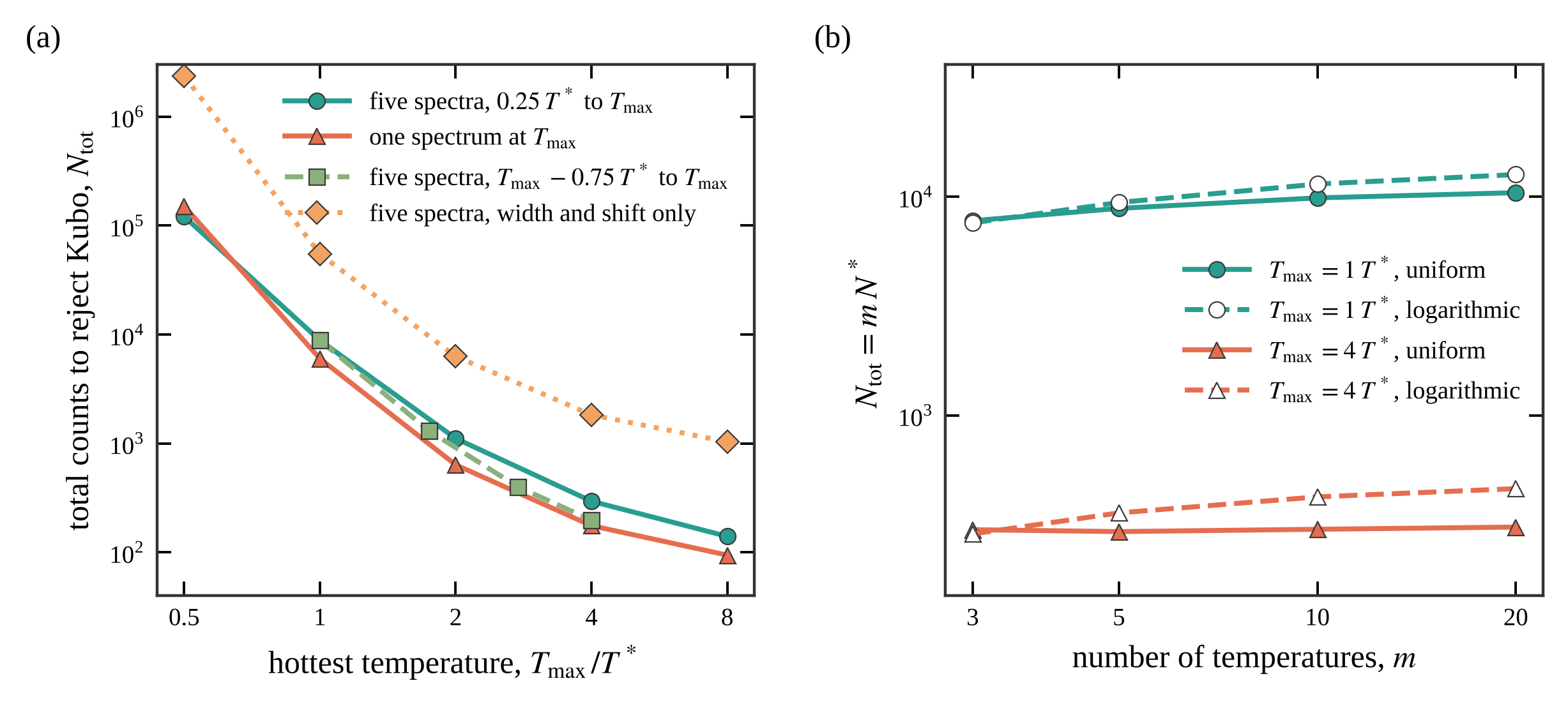}
\caption{Total counts $N_{\rm tot}=mN^{*}$ needed to reject the Kubo model with exchange data ($\gamma/\Omega=0.2$,
$g=0.05\,\Omega^{3}$, $\Gamma_0=0.02\,\Omega$; $m$, number of spectra; $N^{*}$, threshold per spectrum). (a) Versus the hottest temperature in the data: five equally spaced spectra from
$0.25\,T^{*}$ to $T_{\max}$ (circles), a single spectrum at $T_{\max}$ (triangles), five spectra in a window of fixed width
$0.75\,T^{*}$ ending at $T_{\max}$ (squares), and the five-point series analyzed through Lorentzian widths and shifts only
(diamonds). (b) Versus the number of temperatures $m$ between $0.25\,T^{*}$ and $T_{\max}$, with uniform (filled, solid) and
logarithmic (open, dashed) spacing.}
\label{fig:controls}
\end{figure*}

Raising $T_{\max}$ with the first temperature fixed widens the window and, at the same time, increases the largest
coupling $\Xi_{\max}=T_{\max}/T^{*}$ reached by the series. Figure~\ref{fig:controls} separates the two effects for the Kubo
competitor at $\gamma/\Omega=0.2$, with the total number of counts $N_{\rm tot}=mN^{*}$ as the measure of cost.

(i) \emph{One spectrum against five.} A single spectrum at $T_{\max}$ needs fewer total counts than the five-point series whenever $T_{\max}\ge T^{*}$:
$6.0\times10^{3}$, $635$, $175$ and $94$ at $T_{\max}/T^{*}=1$, $2$, $4$ and $8$, against $8.8\times10^{3}$, $1.1\times10^{3}$, $294$ and $140$.
Only in the weakest window ($T_{\max}=0.5\,T^{*}$) is the series slightly better ($1.2\times10^{5}$ against $1.5\times10^{5}$).

(ii) \emph{Same width, higher position.} A window of fixed width $0.75\,T^{*}$ moved upward reduces $N_{\rm tot}$ from $8.8\times10^{3}$ (top at $T^{*}$) to
$1.3\times10^{3}$, $398$ and $197$ (top at $1.75$, $2.75$ and $4\,T^{*}$), close to the single-spectrum values.

(iii) \emph{Same window, more spectra.} From $m=3$ to $20$, $N_{\rm tot}$ changes from $7.7\times10^{3}$ to
$1.0\times10^{4}$ ($T_{\max}=T^{*}$) and from $300$ to $308$ ($T_{\max}=4\,T^{*}$) for uniform spacing. Logarithmic spacing, which
places more spectra at low temperature, costs up to 1.5 times more.

Proposition~\ref{prop:scaling} explains these results, and we tested the explanation by removing the higher cumulants. We fitted the Kubo
model to an exchange process truncated at its second cumulant, $\ln\Phi=\ii\kappa_1-\kappa_2/2$ with $\kappa_2$ from Eq.~\eqref{eq:Cdw}, and compared the divergence with that of the exact process.
For a single spectrum between $0.5\,T^{*}$ and $4\,T^{*}$ only 3\%--7\% of the divergence survives the truncation, and 90\%--96\% of the weighted squared residual of the exact
fit is antisymmetric about the peak. A Kubo band matches the center and the width of one exchange band, and what gives the exchange
band away is its asymmetry, that is, the odd cumulants starting with $\kappa_3$. Relative to $\kappa_2$ these grow as $T/T^{*}$
and faster, so a hotter spectrum carries more information per count and a colder one, which widens the window, carries less.

In a series the thermal law of $\kappa_2$ is a second signature. The truncated process, whose bands are individually close to Kubo bands,
is still rejected by a five-point series, with 63\%--78\% of the exact divergence, because its $\kappa_2$ grows as $T^{2}$ and not as $T$. The two signatures are
not additive, and both strengthen with the coupling. This is why the series and the single hot spectrum cost about the same number of
counts, and why the largest $T/T^{*}$ matters more than the extent of the window.

This is a statement about counting statistics within the two models. It does not recommend recording one spectrum. A
single band tests only whether the shape is that of a Kubo model, and an asymmetric band can also
come from a neighboring band, a background, a Fermi resonance or baseline errors; Sec.~\ref{sec:robust} shows how
fragile single-spectrum verdicts are at weak coupling. The signature of a mechanism is the thermal scaling of the
cumulants, and only a temperature series can test it.

(iv) \emph{Widths and shifts alone.} The usual analysis of the temperature dependence of width and shift answers a narrower question: whether they
follow the affine laws $\omega_{\rm c}=c_0+sT$ and $\Gamma=\Gamma_0'+bT$ expected for Kubo motional narrowing. We fitted a
Lorentzian center and half width $\Gamma_j$ to each spectrum by minimum divergence in the same
frequency window and weighted the residuals of the affine laws, $\delta c_j$ and $\delta\Gamma_j$, with the Lorentzian Fisher information, so that the
divergence is $\sum_j[(\delta c_j)^{2}+(\delta\Gamma_j)^{2}]/(4\Gamma_j^{2})$. This route needs $N^{*}=4.7\times10^{5}$, $1.1\times10^{4}$, $1.26\times10^{3}$, $365$ and $207$ for $T_{\max}/T^{*}=0.5$, $1$, $2$, $4$ and $8$,
6 to 20 times the full-shape thresholds [diamonds in Fig.~\ref{fig:controls}(a)]. A more flexible law, such as
$\Gamma(T)=\Gamma_0'+a_1T+a_2T^{2}$, fits the exchange width exactly and rejects nothing; it is equally consistent with
anharmonic decay (Sec.~\ref{sec:discussion}).

\subsection{Width-based discrimination at weak coupling}
\label{sec:prop4}

In the motional-narrowing regime the exchange band is approximately Lorentzian, with half width given by the
integral of Eq.~\eqref{eq:Cdw},
\begin{equation}
\Gamma_{\rm X}(T)=\Gamma_0+\int_0^\infty C_{\delta\omega}(t)\,\dd t=\Gamma_0+c\,T^{2}.
\label{eq:GammaX}
\end{equation}
Using Eq.~\eqref{eq:Cq}, the integral has the closed form
\begin{equation}
c=2g^{2}\!\int_0^\infty\!\frac{C_q(t)^{2}}{T^{2}}\dd t=\frac{g^{2}(\Omega^{2}+\gamma^{2})}{\Omega^{6}\gamma}
\;\xrightarrow{\;\gamma\ll\Omega\;}\;\frac{g^{2}}{\Omega^{4}\gamma},
\label{eq:c}
\end{equation}
which in the envelope limit coincides with the width $\Gamma+2\alpha_d^{2}\Gamma_d$ of Ref.~\cite{ZhangDykman2015}. The Kubo
model in the same regime has $\Gamma_{\rm K}(T)=\Gamma_0'+D\tau T$, linear in $T$.

\begin{proposition}[Width-based estimate]
\label{prop:rule}
If both models are Lorentzian with shifts linear in $T$, then to leading order
\begin{equation}
N^{*}\simeq\frac{20}{\sum_j(\delta_j/\Gamma_j)^{2}},
\label{eq:prop4}
\end{equation}
where $\Gamma_j=\Gamma_{\rm X}(T_j)$ and $\delta_j$ is the residual at $T_j$ of the $\Gamma_j^{-2}$-weighted affine fit of
$cT^{2}$. For a window of width $\Delta T$, $\delta_j\propto c\,(\Delta T)^{2}$ and $N^{*}\propto(\Delta T)^{-4}$.
\end{proposition}

\begin{proof}
The Fisher information per count of the scale parameter of a Lorentzian is $I_\Gamma=1/(2\Gamma^{2})$. For a
small width mismatch $\delta$, $\KL\simeq\tfrac12I_\Gamma\delta^{2}=\delta^{2}/(4\Gamma^{2})$. Minimizing
$\sum_j\delta_j^{2}/(4\Gamma_j^{2})$ over the affine law of the Kubo model is a weighted least-squares fit, and
Eq.~\eqref{eq:Nstar} gives Eq.~\eqref{eq:prop4}.
\end{proof}

The proposition is elementary (it is the leverage of a weighted straight-line fit to a parabola), and we use it
only to make the cost of width-based discrimination explicit. For five temperatures from $0.02\,T^{*}$ to $0.02\,T^{*}+\Delta T$ (a weaker range than in
Fig.~\ref{fig:map}, which starts at $0.25\,T^{*}$) and $\gamma/\Omega=0.2$, the ratio of the exact $N^{*}$ to Eq.~\eqref{eq:prop4} is
0.13, 0.63, 0.85, 0.95, 1.00 and 1.03 for $\Delta T/T^{*}=0.02$, 0.06, 0.10, 0.14, 0.18 and 0.22. The estimate is accurate
to a few percent for $\Delta T\gtrsim0.14\,T^{*}$ and overestimates the counts by up to a factor of 8 in narrower windows; it
is not a bound in either direction. Allowing a quadratic shift in the Kubo model changes the exact $N^{*}$ by at most 3.2\%,
so the additional information at narrow windows comes from departures from the Lorentzian shape, which
Eq.~\eqref{eq:prop4} omits. In this range the exchange broadening changes the width by less than 4\% across the window
and $N^{*}$ lies between $4\times10^{5}$ and $7\times10^{8}$. Width-based assignment at weak coupling is impractical, in
line with Sec.~\ref{sec:controls}.

\subsection{Fractional memory}
\label{sec:memory}

For data generated with the fractional kernel~\eqref{eq:frac} ($\alpha=1/2$, $\gamma_\alpha=0.2$), the Kubo model is rejected with
$N^{*}=180$ and $55$ for $T_{\max}=2$ and $4\,T^{*}$, comparable to the Markovian case, but a Markovian exchange model with
effective damping $\gamma_{\rm eff}=0.18$ and $0.19$ requires $N^{*}=7.5\times10^{3}$ and $2.4\times10^{3}$. For
other kernels at $T_{\max}=4\,T^{*}$, the counts needed to detect memory range from $7.4\times10^{2}$ ($\alpha=0.3$) to
$9.1\times10^{3}$ ($\alpha=0.7$), 18 to 390 times those that reject the Kubo model with the same data. The fractional model has five parameters against four, so that
with BIC the penalty acts against the true model [case (c) of Sec.~\ref{sec:evidence}] and the thresholds for memory rise by factors of 1.9--2.2. Refining the embedding of
Appendix~\ref{app:prony} changes $N^{*}$ by at most 0.3\% (Table~S3~\cite{SM}). Within the kernels tested, memory of the low-frequency mode is
the feature hardest to detect. A power-law kernel describes a mode damped by a bath with a broad
distribution of relaxation times, as for a librational or rattling mode in a disordered
environment~\cite{Schweizer1982}, and telling such a bath from an effective Markovian one by line shapes alone takes very large
counts. This is expected for $\alpha\to1$, where the kernel approaches the Markovian limit $\gamma_\alpha\delta(t)$.

\section{Monte Carlo calibration of \texorpdfstring{$N^{*}$}{N*}}
\label{sec:mc}

\begin{figure*}[t]
\includegraphics[width=\textwidth]{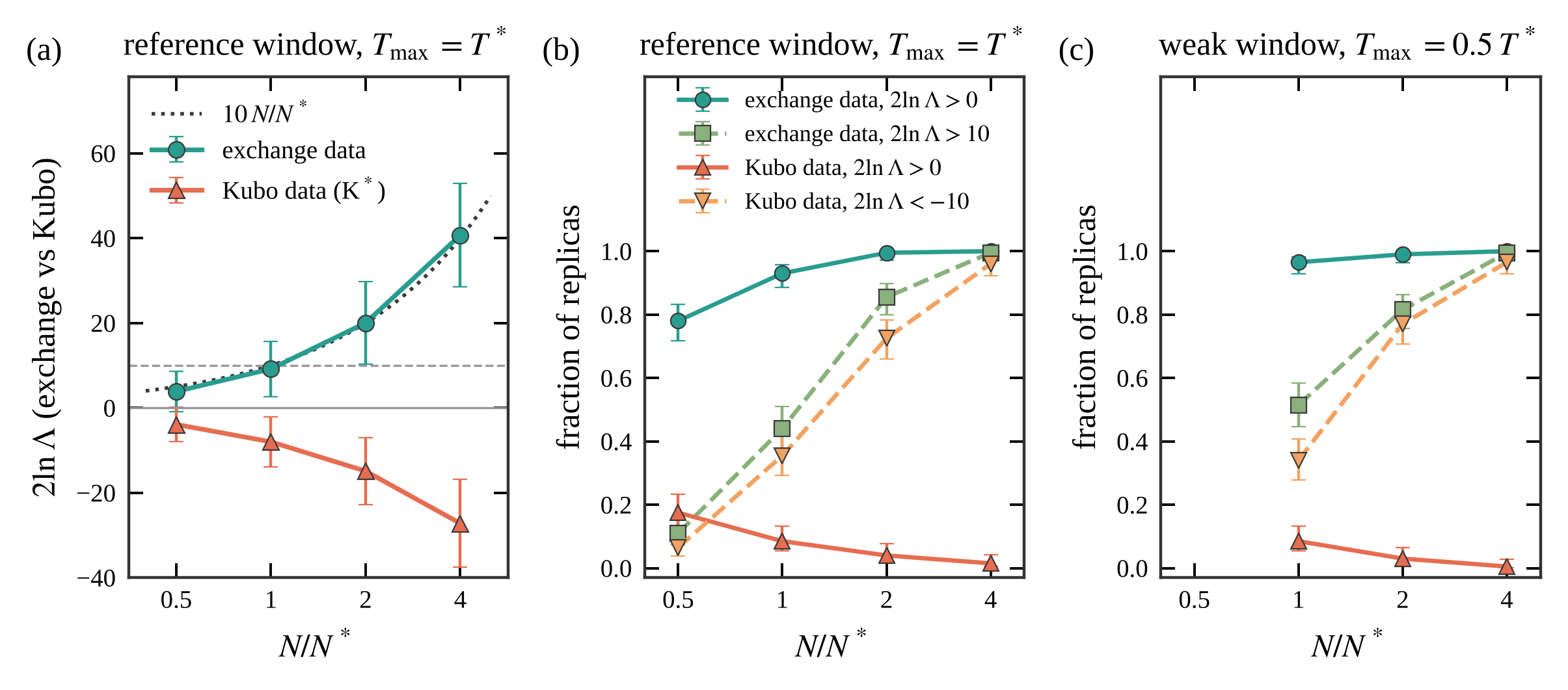}
\caption{Monte Carlo calibration of $N^{*}$ for the reference series ($\gamma/\Omega=0.2$, five temperatures from $0.25\,T^{*}$ to
$T^{*}$, $N^{*}=1.76\times10^{3}$ counts per spectrum) and for the weak window ($T_{\max}=0.5\,T^{*}$, $N^{*}=2.43\times10^{4}$), 200 replicas per
level. $\Lambda$ is the likelihood ratio of exchange to Kubo. (a) Reference window: mean $\pm$ standard deviation of $2\ln\Lambda$ with exchange data (circles) and with
data from the pseudo-true Kubo model K$^{*}$ (triangles). Dotted line: asymptotic mean $10\,N/N^{*}$; dashed line: very strong evidence. (b) Reference and
(c) weak window: fraction of replicas with $2\ln\Lambda>0$ and $2\ln\Lambda>10$ for exchange data, and with $2\ln\Lambda>0$ (wrong
choice) and $2\ln\Lambda<-10$ for Kubo data. Bars are 95\% Wilson intervals.}
\label{fig:mc}
\end{figure*}

Equation~\eqref{eq:Nstar} rests on the asymptotic mean of $2\ln\Lambda$. Its meaning for finite data has to be found by
simulation, and this calibration is what turns $N^{*}$ into a usable criterion. We
simulated two series at their thresholds ($\gamma/\Omega=0.2$, five temperatures from $0.25\,T^{*}$): the reference window,
$T_{\max}=T^{*}$ with $N^{*}=1.76\times10^{3}$, and the weak window, $T_{\max}=0.5\,T^{*}$ with $N^{*}=2.43\times10^{4}$. For each count
level, $N/N^{*}=0.5$, 1, 2 and 4 (1, 2 and 4 in the weak window), we drew 200 sets of multinomial counts per spectrum from the
exchange model and 200 from the pseudo-true Kubo model K$^{*}$, fitted both models to each set by maximum likelihood and
recorded $2\ln\Lambda=2(\ell_{\rm X}-\ell_{\rm K})$. The Kubo model was started from K$^{*}$, the exchange model from the generating values
and, on K$^{*}$ data, also from its own pseudo-true values, keeping the better optimum. Both models have four parameters, so this
statistic equals the BIC difference. Proportions below are out of 200 replicas, with 95\% Wilson intervals in brackets
(Fig.~\ref{fig:mc}).

At $N=N^{*}$ the exchange model is preferred in 93\% [89, 96] of the exchange data sets of the reference window and in 96.5\% [93, 98] of
those of the weak window. Kubo data are wrongly assigned to exchange in 8.5\% [5, 13] of the replicas in both windows, and they never
reach $2\ln\Lambda>10$ (0 of 200 at every level, upper bound 1.9\%). Very strong evidence, $2\ln\Lambda>10$, is rarer: 44\% [37, 51] and 51.5\% [45, 58] of the
exchange data sets at $N^{*}$, 86\% [80, 90] and 81.5\% [76, 86] at $2N^{*}$, and 99.5\% [97, 99.9] in both windows at $4N^{*}$. The false
preference for exchange falls to 4\% and 3\% at $2N^{*}$ and to 1.5\% and 0.5\% at $4N^{*}$, and is 17.5\% at $0.5N^{*}$ in the reference window.

The mean of $2\ln\Lambda$ follows the asymptotic line: 3.9, 9.2, 20.0 and 40.7 at $N/N^{*}=0.5$, 1, 2 and 4, against 5, 10, 20 and
40. The standard deviations, 4.8, 6.5, 9.7 and 12.1, are comparable to the mean near $N^{*}$, as expected for non-nested
models~\cite{Vuong1989}. $N^{*}$ therefore marks the onset of reliable discrimination, and very strong evidence in most data sets
takes two to four times more counts. The calibration in units of $N^{*}$ is nearly the same in two windows whose thresholds differ by a factor of 14, which
supports its use elsewhere, although we tested only these two. In a separate check on 40 fits of the reference window refitted from random starts,
the exchange optimum improved by at most 0.52 in $\ell$, which can move only replicas within that margin of a boundary.

\section{Robustness and the misfit bound}
\label{sec:robust}

No set of preselected models is exact, so the data always contain something that both models leave out. We first ask in general how
large that misfit can be before it decides the verdict, and then test specific departures.

\subsection{A bound on the misfit a verdict can survive}
\label{sec:bound}

For nearby distributions $\KL\simeq d^{2}/2$, where $d^{2}=4\sum_k(\sqrt{p_k}-\sqrt{q_k})^{2}$ is, up to a constant factor, the squared Hellinger distance,
summed over the spectra of a series. The quantity $d$ is a metric, and this suffices for the following bound.

\begin{proposition}[Misfit bound]
\label{prop:misfit}
Let $p$ be the distribution that generates the data, $\hat p_{\rm X}$ and $\hat p_{\rm K}$ the closest members of the two model
families, and $d_{\rm X}=d(p,\hat p_{\rm X})$ and $d_{\rm K}=d(p,\hat p_{\rm K})$ their misfits. Let $D_{\rm X}=\min_{\rm K}d(\hat p_{\rm X},p_{\rm K})$
and $D_{\rm K}=\min_{\rm X}d(\hat p_{\rm K},p_{\rm X})$ be the discriminating distances. Then
\begin{equation}
\max(D_{\rm X}-2d_{\rm X},\,-D_{\rm K})\;\le\;d_{\rm K}-d_{\rm X}\;\le\;D_{\rm X} .
\label{eq:misfit}
\end{equation}
\end{proposition}

\begin{proof}
Let $p_{\rm K}'$ be the Kubo distribution closest to $\hat p_{\rm X}$. By the triangle inequality $d_{\rm K}\le d(p,p_{\rm K}')\le d_{\rm X}+D_{\rm X}$,
which is the upper bound. Exchanging the models gives $d_{\rm X}\le d_{\rm K}+D_{\rm K}$. Finally
$D_{\rm X}\le d(\hat p_{\rm X},\hat p_{\rm K})\le d_{\rm X}+d_{\rm K}$, so that $d_{\rm K}-d_{\rm X}\ge D_{\rm X}-2d_{\rm X}$.
\end{proof}

In terms of the ratio of the misfit divergence to the discriminating divergence,
\begin{equation}
\mathcal{R}=\frac{d_{\rm X}^{2}}{D_{\rm X}^{2}}\simeq\frac{\sum_j\KL(p_j\Vert\hat p_{{\rm X},j})}{\min_{\rm K}\sum_j\KL(\hat p_{{\rm X},j}\Vert p_{{\rm K},j})},
\label{eq:R}
\end{equation}
Eq.~\eqref{eq:misfit} has two practical readings. If $\mathcal{R}<1/4$, exchange data with that misfit are always closer to the
exchange model, whatever the origin of the misfit. If $\mathcal{R}\gg1$, exchange data can favor the exchange model by a small relative margin at most, since
$d_{\rm K}/d_{\rm X}\le1+\mathcal{R}^{-1/2}$, and which model comes out ahead depends on what was left out of both.
The likelihood ratio still grows in proportion to $N$ and will eventually look decisive, but both divergences in
Eq.~\eqref{eq:R} are multiplied by the same $N$, so $\mathcal{R}$ does not improve with counting. The two conditions for a verdict are therefore
$N\gtrsim N^{*}$, on the counts, and $\mathcal{R}<1/4$, on the models. The second is sufficient and not necessary. For
weighted least squares with fixed weights, $d^{2}$ is $\chi^{2}$ itself and Eq.~\eqref{eq:misfit} is exact.

\subsection{Tests on specific departures}
\label{sec:tests}

\begin{figure*}[t]
\includegraphics[width=\textwidth]{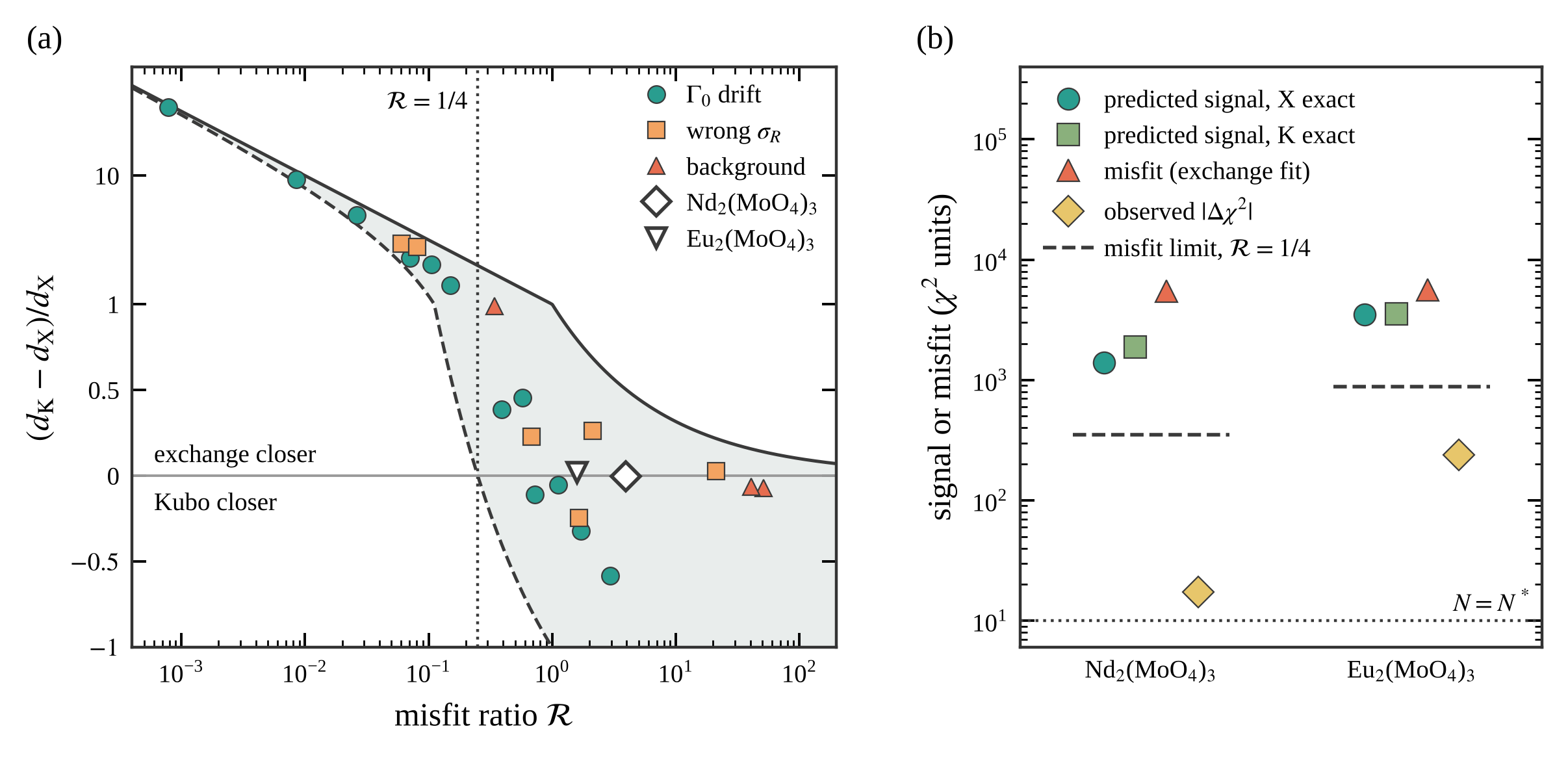}
\caption{Misfit bound. (a) Relative difference between the misfits of the Kubo and exchange fits, $d=(2\,\Sigma\KL)^{1/2}$, versus the misfit ratio $\mathcal{R}$, Eq.~\eqref{eq:R}, for synthetic exchange data with
an unfitted departure ($\gamma/\Omega=0.2$, all windows of Sec.~\ref{sec:tests}): drift of $\Gamma_0$ (circles), wrong instrument width $\sigma_R$ (squares), flat background (triangles). Points above
zero give the correct verdict. Solid and dashed lines: upper bound $\mathcal{R}^{-1/2}$ and lower bound $\mathcal{R}^{-1/2}-2$ from Eq.~\eqref{eq:misfit}; dotted line: $\mathcal{R}=1/4$. Open symbols: measured spectra
of Sec.~\ref{sec:experiment}, with $d^{2}=\chi^{2}-(n-k)$. Four background tests with $\mathcal{R}>10^{3}$ and ordinates between $-0.04$ and 0 are off scale. (b) Measured spectra: predicted signals if
the fitted exchange (circles) or Kubo (squares) model were exact, observed misfit of the exchange fit (triangles), observed $|\chi^{2}_{\rm K}-\chi^{2}_{\rm X}|$ (diamonds), and the
largest misfit compatible with a guaranteed verdict (dashed). Dotted line: signal of 10, reached at $N=N^{*}$.}
\label{fig:misfit}
\end{figure*}

Figure~\ref{fig:misfit}(a) and Table~\ref{tab:robust} show the tests at $\gamma/\Omega=0.2$, in the weak window
$[0.25,0.5]\,T^{*}$, where experiments are likely to operate (Sec.~\ref{sec:regime}), in the intermediate window
$[0.25,1]\,T^{*}$, in a strong window $[0.25,4]\,T^{*}$, and for single spectra. Data were generated by a modified exchange model and fitted by both models. All
25 cases with an unfitted departure obey Eq.~\eqref{eq:misfit}. The 12 cases with $\mathcal{R}<0.7$ give the correct verdict, although Eq.~\eqref{eq:misfit} guarantees it only for the eight below $1/4$. Of the 13 cases with
$\mathcal{R}>0.7$, ten are reversed, one is tied and two, both errors of the instrument width, keep the correct sign, one of them with nearly equal divergences. The full list, including the fits in which the departure is a
free parameter of both models, is in Tables~S1 and S2 of the Supplemental Material~\cite{SM}.

\begin{table}[t]
\caption{Selected robustness tests with departures that are not fitted ($\gamma/\Omega=0.2$; windows: weak $[0.25,0.5]\,T^{*}$, intermediate $[0.25,1]\,T^{*}$,
strong $[0.25,4]\,T^{*}$). $\Sigma\KL$, divergences of the Kubo (K) and exchange (X) fits to modified exchange data, in units of
$10^{-4}$; $\mathcal{R}$, misfit ratio of Eq.~\eqref{eq:R}. Drifts of $\Gamma_0$ are relative changes across the window, $\sigma_R$ is the error of the assumed
instrument width, and the background is a fraction of the counts. The last column is the preferred model.}
\label{tab:robust}
\begin{ruledtabular}
\begin{tabular}{llrrrc}
Departure & Window & $\Sigma\KL_{\rm K}$ & $\Sigma\KL_{\rm X}$ & $\mathcal{R}$ & \\
\hline
$\Gamma_0$ drift 2\% & weak & 2.8 & 0.3 & 0.11 & X\\
$\Gamma_0$ drift 7\% & weak & 3.9 & 1.8 & 0.58 & X\\
$\Gamma_0$ drift 10\% & weak & 4.1 & 4.6 & 1.1 & K\\
$\Gamma_0$ drift 20\% & weak & 4.3 & 25.1 & 2.9 & K\\
$\Gamma_0$ drift 24\% & interm. & 37.3 & 19.3 & 0.39 & X\\
$\Gamma_0$ drift 36\% & interm. & 38.6 & 48.7 & 0.72 & K\\
$\Gamma_0$ drift 53\% & strong & 837 & 76.9 & 0.07 & X\\
$\sigma_R$ $-20\%$ & weak & 3.5 & 6.2 & 1.6 & K\\
$\sigma_R$ $-10\%$ & weak & 2.5 & 1.7 & 0.68 & X\\
$\sigma_R$ $+20\%$ & weak & 8.4 & 7.9 & 21 & X\\
Background 0.5\% & weak & 24.4 & 28.3 & 51 & K\\
Background 2\% & interm. & 327 & 372 & 41 & K\\
Background 2\% & one, $T^{*}$ & 54.4 & 54.4 & $>10^{5}$ & K\\
Background 2\% & one, $4\,T^{*}$ & 283 & 71.3 & 0.34 & X\\
\end{tabular}
\end{ruledtabular}
\end{table}

\emph{Drift of the background width.} With $\Gamma_0(T)=\Gamma_0[1+\varepsilon(T/T_{\rm ref}-1)]$ and $T_{\rm ref}$ the mean
temperature of the series, the misfit of the exchange model grows with $\varepsilon$ faster than that of the Kubo model, whose linear width absorbs part of
a linear drift. In the weak window the verdict survives changes of $\Gamma_0$ of 2\% and 7\% across the window and reverses at 10\%. In the
intermediate window it survives 24\% and reverses at 36\%, and in the strong window it survives 53\%, although the fitted exchange
parameters are then biased. Fitting the drift in both models, as a linear or a quadratic law, restores the verdict at up to 2.2 times the counts
in the weak window and 1.5 times in the intermediate one. A quadratic drift of $\Gamma_0$ is therefore not degenerate with exchange broadening.

\emph{Instrument, background and overlapping band.} In the weak window an instrument width assumed 20\% too small reverses the verdict, one
20\% too large leaves it almost undecided, and errors of $\pm10\%$ preserve it. The instrument function must
therefore be known to about 10\% at weak coupling, or fitted. An unmodeled flat background reverses the verdict at 0.5\% of the counts in the weak
window ($7\times10^{-5}$ of the peak per bin) and at 2\% in the intermediate one. When the background is fitted in both models the verdict is correct again
and $N^{*}$ rises by factors of 1.6--1.8 and 1.2--1.3. A neighboring Lorentzian band with 30\% of the counts, with free center, width and
weight, costs a factor of 2.0--2.5.

\emph{Single spectra.} A single spectrum is more exposed. With a 2\% unmodeled background, the two models are tied at $0.5\,T^{*}$, the
Kubo model is preferred at $T^{*}$, and only at $4\,T^{*}$ is the verdict correct. A fitted overlapping band raises the single-spectrum thresholds by
factors of 9, 16 and 7, against about 2 for the series. The temperature series is the more robust design even where one hot spectrum is cheaper in counts.

\emph{Mixed modulation.} For independent Kubo and exchange contributions, $\Phi=\Phi_{\rm K}\Phi_{\rm X}$ (Sec.~\ref{sec:exact}), with the
Kubo part in the motional-narrowing limit ($\tau=0.5$) and a width equal to $r$ times the exchange width at $T^{*}$, the counts per spectrum that reject the
pure Kubo model at $T_{\max}=T^{*}$ are $1.9\times10^{3}$, $2.5\times10^{3}$ and $5.7\times10^{3}$ for $r=0.3$, 1 and 3, and those that reject the pure exchange model
are $9.4\times10^{3}$, $1.06\times10^{3}$ and $139$. With comparable contributions both pure models are rejected at similar signal
levels.

\section{Identifiability in the envelope limit}
\label{sec:envelope}

The previous sections compare models. The same Fisher matrix also tells which parameters of the exchange model can be determined once it is
accepted.

\begin{figure*}[t]
\includegraphics[width=\textwidth]{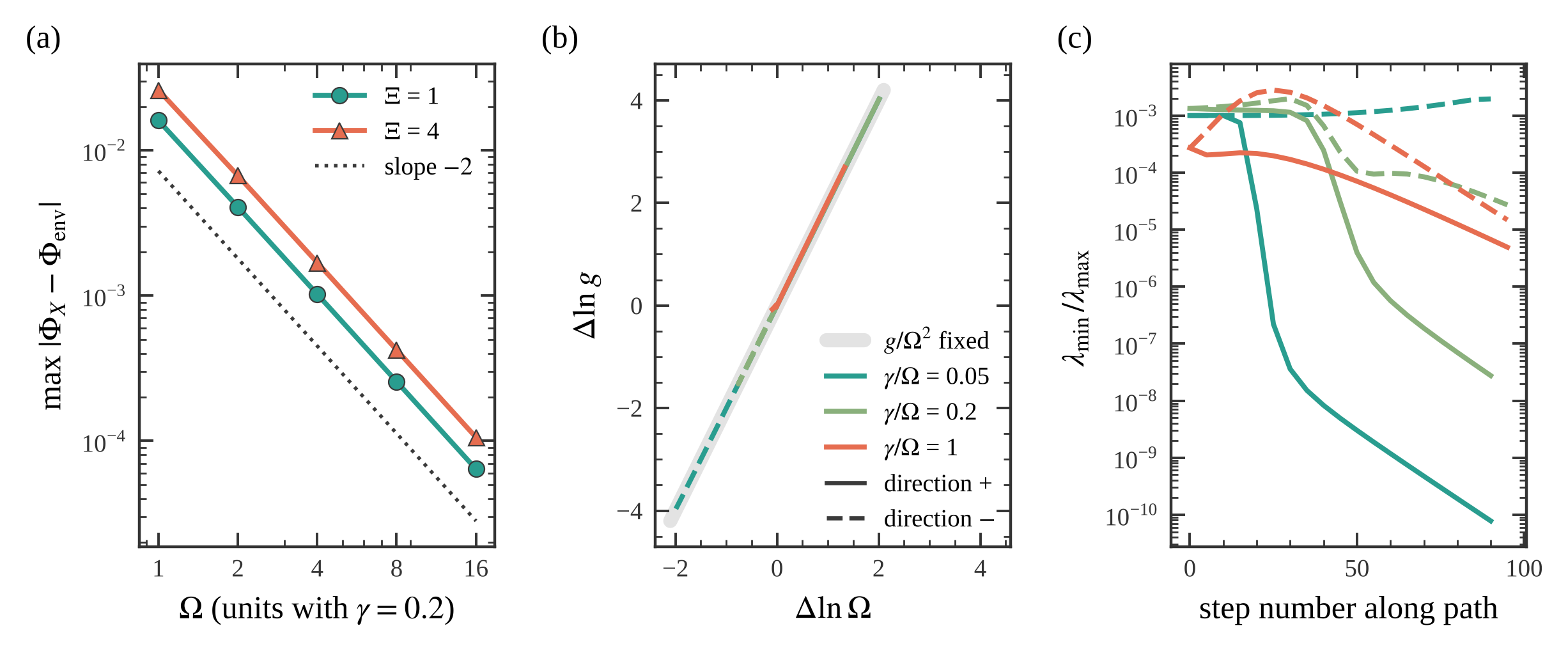}
\caption{(a) Maximum deviation between the exact exchange correlation function and the envelope form,
Eq.~\eqref{eq:env}, as $\Omega\to\infty$ at fixed $g/\Omega^{2}$ ($\gamma=0.2$, $T=1$, $\Xi=1$ and 4); dotted:
slope $-2$. (b) Paths along the sloppiest Fisher eigenvector of the exchange model from the reference point
(solid: direction $+$; dashed: direction $-$; five temperatures from $0.25\,T^{*}$ to $4\,T^{*}$); grey band: fixed
$g/\Omega^{2}$, Eq.~\eqref{eq:null}. (c) Ratio of extreme Fisher eigenvalues along the paths; step 0 is the reference point.}
\label{fig:env}
\end{figure*}

\begin{proposition}[Envelope limit]
\label{prop:envelope}
For $\Omega\to\infty$ at fixed $g/\Omega^{2}$, $\gamma$ and $T$,
\begin{equation}
\Phi_{\rm X}(t)\;\to\;\Phi_{\rm env}(t)=\frac{\ee^{\gamma_{\rm e} t}}{\cosh \varpi_{\rm e} t+\frac12\bigl(\frac{\gamma_{\rm e}}{\varpi_{\rm e}}+\frac{\varpi_{\rm e}}{\gamma_{\rm e}}\bigr)\sinh \varpi_{\rm e} t},
\label{eq:env}
\end{equation}
\begin{equation}
\gamma_{\rm e}=\frac{\gamma}{2},\qquad \varpi_{\rm e}=\gamma_{\rm e}\,(1-4\ii \alpha_{\rm e})^{1/2},\qquad \alpha_{\rm e}=\frac{gT}{\Omega^{2}\gamma}=\frac{\Xi}{4},
\label{eq:envpar}
\end{equation}
with corrections of order $\Omega^{-2}$.
\end{proposition}
The derivation (Appendix~\ref{app:envelope}) writes $q=\mathrm{Re}(z\,\ee^{-\ii \Omega t})$, averages over the fast
rotation, and reduces $\Phi_{\rm X}$ to two independent scalar Riccati problems. Equation~\eqref{eq:env} is the known
result for a mode dispersively coupled to a fluctuating mode~\cite{Dykman1971,ZhangDykman2015}. The rotational
invariance of the averaged process removes all first-order corrections, which gives the $\Omega^{-2}$ order
(Appendix~\ref{app:envelope}); numerically [Fig.~\ref{fig:env}(a)] the deviation decreases by a factor $4.00$ per doubling of
$\Omega$ and is $2$--$3\times10^{-2}$ in $\Phi$ at $\gamma/\Omega=0.2$.

\paragraph*{Three kinds of non-identifiability.} We distinguish, following the sloppy-model
literature~\cite{Transtrum2011,Transtrum2015,Quinn2023}, (i) structural non-identifiability, where different parameters give the same
distribution of counts; (ii) practical non-identifiability, where the distributions differ but not enough for the
available counts; and (iii) numerical ill-conditioning of the estimation. In the parameters
$\theta=(\ln\Gamma_0,\ln g,\ln\Omega,\ln\gamma)$, $\Phi_{\rm env}$ depends on $g$ and $\Omega$ only through $\alpha_{\rm e}$, and
\begin{equation}
\dd\ln\alpha_{\rm e}=\dd\ln g-2\,\dd\ln\Omega
\label{eq:null}
\end{equation}
at fixed $\gamma$ and $T$. Hence $\bm{v}=(0,2,1,0)$ satisfies $\bm{v}\cdot\nabla_\theta\Phi_{\rm env}=0$ and $F\bm{v}=0$ for any temperature series and any
signal level: in the limit the degeneracy is structural, and only $g/\Omega^{2}$ is identifiable.

At finite $\Omega$ it is practical. At the reference point ($\gamma/\Omega=0.2$, five temperatures from $0.25\,T^{*}$), the smallest eigenvector of $F$
is $(0.005,0.894,0.447,-0.028)$, already parallel to $\bm{v}/|\bm{v}|=(0,0.894,0.447,0)$, and the eigenvalue ratio
$\lambda_{\min}/\lambda_{\max}$ is $5.9\times10^{-5}$ for $T_{\max}=T^{*}$ and $1.3\times10^{-3}$ for $T_{\max}=4\,T^{*}$. The relative uncertainty along $\bm{v}$ then exceeds that along
the stiffest direction by factors $(\lambda_{\max}/\lambda_{\min})^{1/2}\approx130$ and $27$. In counts, the Cram\'er--Rao bound gives a 10\% relative uncertainty on
$g$ with $7.7\times10^{4}$ counts per spectrum for $T_{\max}=T^{*}$ and $2.3\times10^{3}$ for $4\,T^{*}$, and on $\Omega$ with
$1.9\times10^{4}$ and 580, whereas the combination $g/\Omega^{2}$ needs only 37 and 25. Assigning separate values to $g$ and $\Omega$ is
therefore far more demanding than rejecting the Kubo model.

Two independent checks support these numbers. The Fisher matrix
computed as the Hessian of the expected divergence, instead of from the Jacobian of $p$, gives the same counts to 0.1\%.
Maximum-likelihood fits to 200 simulated data sets per case come close to the bound: at $T_{\max}=4\,T^{*}$ with
$2.3\times10^{3}$ counts per spectrum the spread of $\ln g$ is 0.116 (95\% interval 0.106--0.129) against 0.100 predicted, an
excess that falls to 8\% with ten times more counts; at $T_{\max}=T^{*}$ with $7.7\times10^{5}$ counts it is 0.0345 against
0.0317; and the spread of $\ln(g/\Omega^{2})$ agrees with the bound within 5\% in all three cases. The counts above are lower
limits that finite data exceed by at most about a third.

Following the sloppiest eigenvector from the reference point
[Fig.~\ref{fig:env}(b)], the parameters move along $\Delta\ln g=2\,\Delta\ln\Omega$ and the eigenvalue ratio drops to $7.8\times10^{-11}$ ($\gamma/\Omega=0.05$) and $2.8\times10^{-8}$ ($\gamma/\Omega=0.2$)
[Fig.~\ref{fig:env}(c)]. These integral curves are a proxy for the geodesics used to locate manifold
boundaries~\cite{Transtrum2015,Quinn2023}; the boundary itself is identified analytically by
Proposition~\ref{prop:envelope}. The degeneracy is specific to linear spontaneous spectra. Resonant driving breaks it,
because the response then depends on $g$ and $\Omega$ separately~\cite{ZhangDykman2015,Maillet2017}.

\paragraph*{Relation to the anharmonic line shape.} With $\gamma_{\rm e}\to\Gamma$, the denominators of Eqs.~\eqref{eq:env}
and \eqref{eq:DK} coincide [$\frac12(\Gamma/\varpi+\varpi/\Gamma)=\Gamma(1-2\ii \alpha_{\rm A})/\varpi$], so that
\begin{equation}
\Phi_{\rm A}(t;\Gamma,\alpha_{\rm A})=\ee^{-\Gamma t}\,\bigl[\Phi_{\rm env}(t;\gamma_{\rm e}=\Gamma,\alpha_{\rm A})\bigr]^{2},
\label{eq:identity}
\end{equation}
an algebraic identity between two closed forms already implicit in Ref.~\cite{ZhangDykman2015}. Physically, A is modulated
by two quadratures of its own amplitude with an intensity weight, and the envelope by two quadratures of the
low-frequency mode. Near the envelope boundary the two line shapes share the same functional form and differ by
the power and by the tie between modulation rate and lifetime in A, which is why A imitates exchange well when
$\gamma/\Omega$ is small [Fig.~\ref{fig:map}(a)].

\section{Illustration on measured spectra}
\label{sec:experiment}

The preceding sections use synthetic data, for which the mechanism is known. We now apply the criterion to a case where it is not, to see
what it returns.

\subsection{Data and models}

The data are Raman spectra of the totally symmetric Mo--O stretching doublet ($\nu_1$, near
937 and 955~cm$^{-1}$) of Nd$_2$(MoO$_4$)$_3$ and Eu$_2$(MoO$_4$)$_3$ single crystals, recorded by the author during his master's
work~\cite{DinizFilho2019} with a resolution better than 2~cm$^{-1}$. We used the 22 spectra from 120 to 300~K of each compound, for which the outer classical limit of
Sec.~\ref{sec:regime} allows a partner mode up to $\Omega\approx80$~cm$^{-1}$ and the working criterion up to 41.7~cm$^{-1}$. Each band
was modeled by the Kubo or the exchange correlation function multiplied by $\exp[-\Gamma_0(T)t]$, with $\Gamma_0(T)$ of the
Balkanski form~\cite{Balkanski1983} for anharmonic population decay, a center shifted linearly with $T$, and a common Gaussian
instrument function of fitted width. In the exchange model $g$ and $\Omega$ enter as $c=g/\Omega^{2}$ and $\Omega$, following
Sec.~\ref{sec:envelope}. The noise variance was estimated from the spectra themselves. For Eu$_2$(MoO$_4$)$_3$ a weak band near
934~cm$^{-1}$, found by inspecting the residuals of a first fit, was added to both models, so that this comparison is not blind.
Spectrometer settings, starting points, noise estimate and all variants of the fits are in the Supplemental Material~\cite{SM}.

\begin{figure*}[t]
\includegraphics[width=\textwidth]{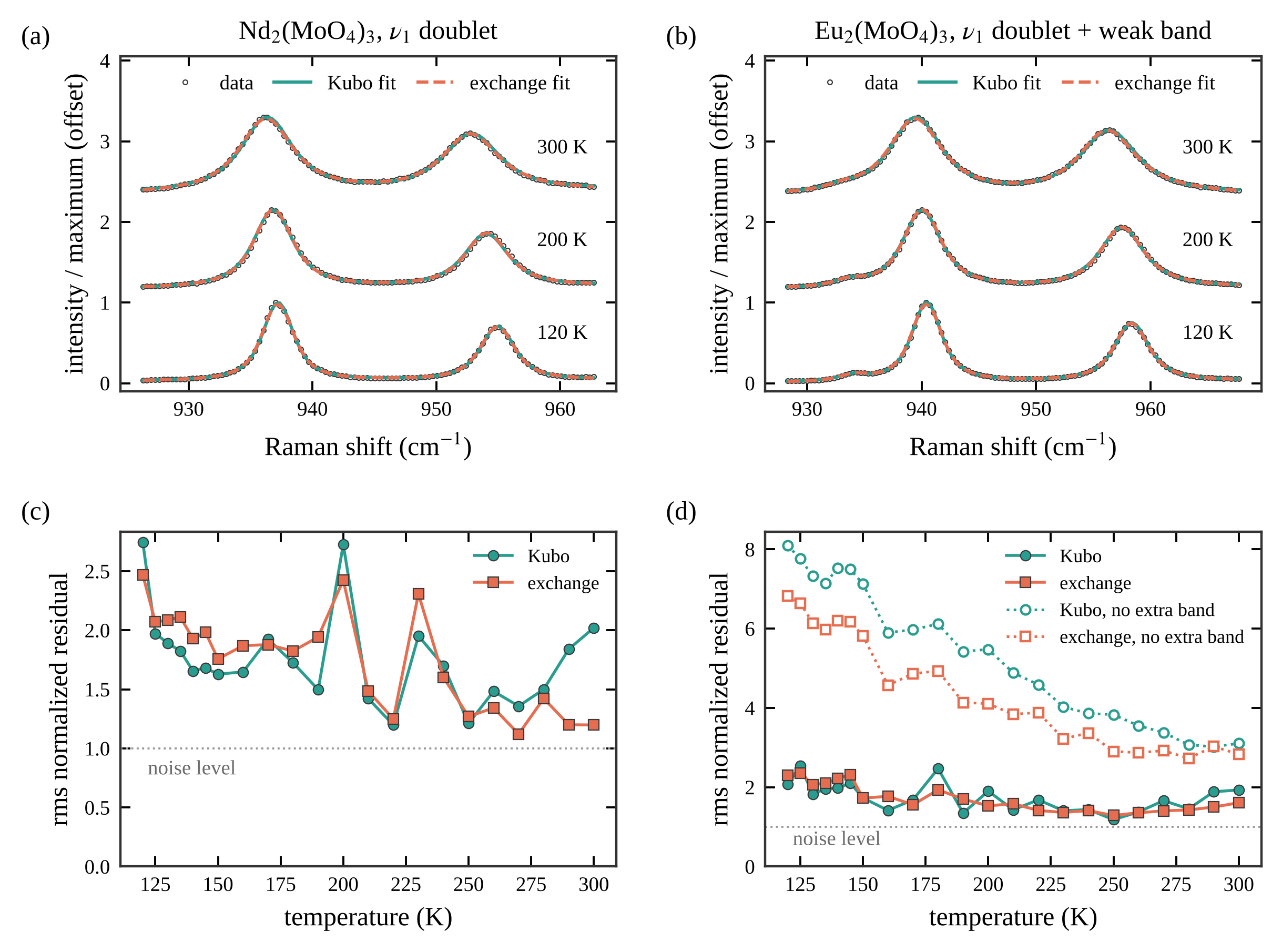}
\caption{Kubo and exchange fits ($\Omega\le80$~cm$^{-1}$) to the $\nu_1$ doublet of (a) Nd$_2$(MoO$_4$)$_3$ and (b) Eu$_2$(MoO$_4$)$_3$,
the latter with a weak extra band near 934~cm$^{-1}$, at three of the 22 temperatures fitted jointly (spectra divided by their maximum and
offset by 1.15). (c), (d) Root-mean-square residual of each spectrum of the two compounds in units of the estimated
noise; open symbols in (d) are fits without the extra band. Dotted line: noise level.}
\label{fig:experiment}
\end{figure*}

\subsection{What the criterion returns}

Neither model reaches the noise level. The best fits have $\chi^{2}/(n-k)\approx3.3$ in both compounds, and the normalized residuals are correlated between neighboring pixels although the
noise is not, which indicates systematic misfit on the scale of the line width. We therefore evaluate both conditions of Sec.~\ref{sec:robust}.

\emph{Counts.} Taking the fitted exchange model as if it were exact, we generated noiseless spectra from it, with the experimental variances, and fitted the Kubo
model to them. The resulting $\chi^{2}_{\rm X\to K}$ is the predicted value of $E[2\ln\Lambda]$ for these data, so the
counts exceed the threshold by a factor $N_{\rm obs}/N^{*}=\chi^{2}_{\rm X\to K}/10$. It is $1401$ for Nd$_2$(MoO$_4$)$_3$ and
$3519$ for Eu$_2$(MoO$_4$)$_3$, that is, 140 and 352 times $N^{*}$. Reversing the roles gives $\chi^{2}_{\rm K\to X}=1878$ and $3532$
(Table~\ref{tab:experiment}). By the first condition, both series are far more than sufficient.

\emph{Misfit.} The systematic misfit, estimated as $E_{\rm M}=\chi^{2}_{\rm M}-(n-k)$, is larger than any of these signals: $5505$ and $5604$ for the exchange
fits. The ratio of Eq.~\eqref{eq:R} is $\mathcal{R}=3.9$ for Nd$_2$(MoO$_4$)$_3$ and $1.6$ for Eu$_2$(MoO$_4$)$_3$, 16 and 6 times the
limit of $1/4$; with the roles of the models exchanged it is 2.9 and 1.7. By the second condition, no verdict is warranted in either compound [open symbols in
Fig.~\ref{fig:misfit}(a) and Fig.~\ref{fig:misfit}(b)].

\begin{table}[t]
\caption{Predicted signal and observed misfit for the measured spectra (22 spectra, 120--300~K, $\Omega\le80$~cm$^{-1}$; Eu fits with the
extra band). $\chi^{2}_{\rm X\to K}$ ($\chi^{2}_{\rm K\to X}$), signal expected if the fitted exchange (Kubo) model were exact; $E_{\rm M}=\chi^{2}_{\rm M}-(n-k)$, misfit of the exchange and Kubo fits;
$\Delta\chi^{2}=\chi^{2}_{\rm K}-\chi^{2}_{\rm X}$, observed signal (positive favors exchange);
$\Delta$BIC $=$ BIC$_{\rm X}-$BIC$_{\rm K}$ (negative favors exchange), and the same after division of $\Delta\chi^{2}$ by $\hat c$, the larger
$\chi^{2}/(n-k)$, and by $\hat c\,\tau_{\rm int}$, with $\tau_{\rm int}$ the integrated autocorrelation time of the residuals.}
\label{tab:experiment}
\begin{ruledtabular}
\begin{tabular}{lrr}
 & Nd$_2$(MoO$_4$)$_3$ & Eu$_2$(MoO$_4$)$_3$\\
\hline
$n$ & 2420 & 2618\\
$k_{\rm K}$, $k_{\rm X}$ & 99, 101 & 124, 126\\
$\chi^{2}_{\rm K}$, $\chi^{2}_{\rm X}$ & 7807, 7824 & 8334, 8096\\
\hline
Predicted $\chi^{2}_{\rm X\to K}$, $\chi^{2}_{\rm K\to X}$ & 1401, 1878 & 3519, 3532\\
$N_{\rm obs}/N^{*}$ & 140 & 352\\
Misfit $E_{\rm X}$, $E_{\rm K}$ & 5505, 5486 & 5604, 5840\\
$\mathcal{R}$ [Eq.~\eqref{eq:R}] & 3.9 & 1.6\\
Observed $\Delta\chi^{2}$ & $-17$ & $+238$\\
\hline
$\Delta$BIC & $+33$ & $-222$\\
$\Delta$BIC, $\hat c$ corrected & $+21$ & $-55$\\
$\Delta$BIC, $\hat c\,\tau_{\rm int}$ corrected & $+14$ & $-3.0$\\
\end{tabular}
\end{ruledtabular}
\end{table}

The observed differences agree with this reading. If either model were exact, $\Delta\chi^{2}$ would be near $+1401$ or $-1878$ in Nd$_2$(MoO$_4$)$_3$
and near $+3519$ or $-3532$ in Eu$_2$(MoO$_4$)$_3$. The values found are $-17$ and $+238$, about 1\% and 7\% of the expected signals, so the
data lie almost midway between the two models. Read without the misfit, the BIC difference of $-222$ in
Eu$_2$(MoO$_4$)$_3$ would count as very strong evidence for exchange. It shrinks to $-3.0$ when the correlated misfit is treated as extra
variance and changes sign in other variants of the fit (Table~S5~\cite{SM}), and the fitted partner modes sit at the bound of the classical range. In
Nd$_2$(MoO$_4$)$_3$ the BIC favors the Kubo model in every variant, by an amount that comes mostly from its two fewer parameters.

The outcome is that Nd$_2$(MoO$_4$)$_3$ gives no conclusive support for exchange broadening and that Eu$_2$(MoO$_4$)$_3$ is
inconclusive. This is the quantitative output of the criterion for data with $\mathcal{R}>1/4$. It does not come from a lack of counts, and
more acquisition time would not change it. The criterion also states what would: with the present signal, a verdict would be guaranteed only if the
misfit fell below $\chi^{2}_{\rm X\to K}/4$, about 350 in Nd$_2$(MoO$_4$)$_3$ and 880 in Eu$_2$(MoO$_4$)$_3$, a reduction by factors of 16 and 6. The extra band
in Eu$_2$(MoO$_4$)$_3$, which alone reduced $\chi^{2}$ from 56\,936 to 8096 in the exchange fit, shows that such a gain can come from the model of the rest of the spectrum. A
measured instrument function, raw detector counts and a quantum treatment of the slow mode are the other missing pieces. We note that $\mathcal{R}$ is evaluated here from fits to the same data;
it diagnoses the comparison after the measurement and was not available as a forecast before it.

\section{Discussion}
\label{sec:discussion}

The threshold $N^{*}$ and the misfit ratio $\mathcal{R}$ answer different questions, and an experiment has to pass both. The first says
whether enough events were recorded for the expected evidence to be decisive if one of the models were exact. The
second says whether the models are close enough to the data for that evidence to refer to the mechanism. Neither depends on details
specific to vibrational spectra. The likelihood of Eq.~\eqref{eq:fisher}, the projection of Eq.~\eqref{eq:pseudo} and the bound of
Proposition~\ref{prop:misfit} apply to any pair of parametric line-shape models, and the Riccati representation covers those driven by linear and quadratic functionals of
OU processes. To plan a measurement one computes $\Sigma\KL$ for the expected parameters, reads off
$N^{*}$, and requires that the known systematic effects stay below a quarter of $\Sigma\KL$. For
data already recorded one evaluates the same quantities at the fitted parameters, as in Sec.~\ref{sec:experiment}.

Raising the hottest temperature of a series widens the window and strengthens the coupling at the same time, and the
controls of Sec.~\ref{sec:controls} show that the second effect is the one that matters. The full line shape tests the
departure from Gaussian modulation through its asymmetry, and the temperature series tests the thermal scaling that identifies a
mechanism. Analyzing only width and shift asks whether they follow the affine laws of motional narrowing, a narrower
question that needs 6 to 20 times more counts and that a flexible quadratic law of the width cannot answer at all.

The physical scale of the coupling decides which regime applies. Since $\Xi=4\Delta_{\rm ex}/\gamma$, values $\Xi\gtrsim2$
require an exchange shift of at least half the damping rate of the low-frequency mode. If, as the illustration of
Sec.~\ref{sec:model} suggests, $\Xi$ is a few tenths at the highest accessible temperature, experiments operate at
$T_{\max}\lesssim T^{*}$. There the full-shape thresholds are $10^{3}$--$10^{5}$ counts per spectrum for $\gamma/\Omega=0.2$
and $\Gamma_0/\gamma=0.1$ (Figs.~\ref{fig:map} and \ref{fig:controls}), and they grow steeply with $\Gamma_0$. Count levels of this order are within reach of current spectrometers;
the systematic departures are harder to control, because the discriminating divergences are only of order
$10^{-4}$--$10^{-3}$. By Eq.~\eqref{eq:R}, everything left out of the models must then add up to a divergence below about $5\times10^{-5}$ in the weak window and $7\times10^{-4}$ in the intermediate one.

Other contributions to the width usually depend on temperature as well. In solids, cubic and quartic anharmonic terms that are linear in the high-frequency
coordinate cause population decay into two and three phonons, with widths that grow as $1+2n$ and $1+3n+3n^{2}$ in the
phonon occupations $n$, that is, as $a_1T+a_2T^{2}$ at high temperature~\cite{Klemens1966,Balkanski1983,Menendez1984}. The exchange
term of Eq.~\eqref{eq:H}, quadratic in the high-frequency coordinate, does not change its quantum number and produces pure
dephasing with the same $T^{2}$ law in motional narrowing [Eq.~\eqref{eq:GammaX}]. Population decay and pure
dephasing are different processes that can share a thermal law, so a quadratic temperature dependence of the width is not by
itself evidence of exchange coupling. Separating them requires a measurement
of the population relaxation, for example in the time domain, after which the remaining dephasing can be analyzed as
here.

Rejecting K means that no Gaussian linear modulation with
temperature-independent dynamics describes the data; retaining X does not by itself establish the microscopic origin.
Mixtures of linear and quadratic modulation reject both pure models (Sec.~\ref{sec:robust}), and other non-Gaussian
mechanisms could imitate exchange, for example sudden jumps of the frequency between discrete values,
as in the two-state model of Anderson and Kubo~\cite{Anderson1954,Kubo1954}. A temperature-dependent inhomogeneous distribution, central to the
homogeneous-versus-inhomogeneous question in liquids~\cite{Schweizer1982}, is not treated. The dynamics of the
slow coordinates is classical. For $k_BT\lesssim\hbar\Omega$, the variance $\langle q^{2}\rangle$ acquires the quantum form of
Sec.~\ref{sec:regime}, the correlation functions lose time-reversal symmetry, and the activated description of the exchange
literature~\cite{Harris1977,Shelby1979,SkinnerHsu1986} becomes appropriate.

In the envelope limit the obstacle is of another kind. The exchange model then has an exact structural
degeneracy, and no number of spontaneous counts separates $g$ from $\Omega$. At finite $\Omega$ the degeneracy is
practical, and its direction is already visible at ordinary parameter values. Measurements that probe the response to a
resonant drive break it~\cite{ZhangDykman2015,Maillet2017}.

\section{Conclusions}
\label{sec:conclusions}

Deciding between dephasing models from spontaneous line shapes is a problem of inference between non-nested stochastic processes, and
it has a quantitative answer. The count threshold $N^{*}$, five divided by the summed Kullback--Leibler divergence of the best
wrong model, marks the onset of reliable discrimination: in Monte Carlo tests it corresponds to 93\%--96.5\% of correct
choices, and very strong evidence in most data sets takes two to four times more counts. Two signatures lie behind it, the
asymmetry due to cumulants of order three and higher and the quadratic thermal law of the second cumulant. Both grow with the coupling, so the threshold is set by the largest $T/T^{*}$ in the data and by
the background width, much more than by the width of the temperature window. Widths and shifts alone need 6 to 20 times more counts.

Counts are only half of the condition. The misfit left by both models has to stay below a quarter of the discriminating divergence for
the verdict to be guaranteed, a limit that does not relax with longer acquisition. At weak coupling this allows a drift of the
background width of a few percent and an unmodeled background well below 1\% of the counts. In the envelope limit of exchange coupling a further, structural limit appears, and only $g/\Omega^{2}$ can be
determined.

The illustration on two rare-earth molybdates shows both conditions at work. The counts exceed $N^{*}$ by factors of 140 and 352, while the
misfit exceeds its limit by factors of 16 and 6, so the criterion returns no conclusive support for exchange broadening in
Nd$_2$(MoO$_4$)$_3$ and an inconclusive result in Eu$_2$(MoO$_4$)$_3$, where a comparison of BIC values alone would have claimed very
strong evidence.

The Riccati representation extends directly to several low-frequency modes and to correlated linear and quadratic couplings.
Quantum statistics of the slow coordinates and temperature-dependent inhomogeneous broadening are the extensions that would bring
the analysis closer to experiments.

\begin{acknowledgments}
The Raman spectra presented in Sec.~\ref{sec:experiment}  were measured at the Laboratory of Vibrational Spectroscopy and Impedance at the Federal University of Maranh\~ao, under the guidance of Prof.~Clenilton Costa dos Santos, whom the authors thank for his mentorship. The authors also acknowledge the Coordination for the Improvement of Higher Education Personnel (CAPES), Brazil, Finance Code 001.
\end{acknowledgments}

\section*{Data availability}
All scripts, numerical data, figures, and tables, including the experimental Raman spectra of Nd$_2$(MoO$_4$)$_3$ and
Eu$_2$(MoO$_4$)$_3$ (44 temperatures each), are openly available at Zenodo~\cite{Zenodo}.

\appendix

\section{Proof of Theorem~\ref{thm:riccati} and the Hamiltonian form}
\label{app:riccati}

Let $\upsilon(\bm{x},t)=E_{\bm x}\bigl[\exp\bigl(\ii \int_0^t\delta\omega(\bm{x}(s))\,\dd s\bigr)\bigr]$ be the conditional
characteristic functional for the initial state $\bm{x}$. By the Feynman--Kac formula it obeys
\begin{equation}
\partial_t\upsilon=(A\bm{x})\cdot\nabla \upsilon+\tfrac12\tr\bigl(Q\,\nabla\nabla^{\T}\upsilon\bigr)+\ii \,\delta\omega(\bm{x})\,\upsilon,
\label{eq:FK}
\end{equation}
with $\upsilon(\bm{x},0)=1$. We try the Gaussian ansatz
\begin{equation}
\upsilon(\bm{x},t)=\exp\bigl[-\bm{x}^{\T}P(t)\bm{x}-\bm{r}(t)^{\T}\bm{x}-c(t)\bigr],
\label{eq:ansatz}
\end{equation}
for which
\begin{align}
\nabla \upsilon&=-(2P\bm{x}+\bm{r})\,\upsilon,\nonumber\\
\nabla\nabla^{\T}\upsilon&=\bigl[(2P\bm{x}+\bm{r})(2P\bm{x}+\bm{r})^{\T}-2P\bigr]\upsilon .
\end{align}
Substituting in Eq.~\eqref{eq:FK} and using
$\tfrac12\tr[Q(2P\bm{x}+\bm{r})(2P\bm{x}+\bm{r})^{\T}]=2\bm{x}^{\T}PQP\bm{x}+2\bm{x}^{\T}PQ\bm{r}+\tfrac12\bm{r}^{\T}Q\bm{r}$,
the coefficients of the quadratic, linear and constant terms in $\bm{x}$ give
\begin{align}
-\dot P&=-(A^{\T}P+PA)+2PQP+\ii M,\\
-\dot{\bm r}&=-A^{\T}\bm{r}+2PQ\bm{r}+\ii \bm{b},\\
-\dot c&=\tfrac12\bm{r}^{\T}Q\bm{r}-\tr(QP),
\end{align}
which are Eqs.~\eqref{eq:riccati}. Finally,
$\Phi(t)=\int \upsilon(\bm{x},t)\,\mathcal N(\bm{x};0,\Sigma)\,\dd\bm{x}$ is a Gaussian integral,
\begin{align}
&\int\ee^{-\frac12\bm{x}^{\T}(\Sigma^{-1}+2P)\bm{x}-\bm{r}^{\T}\bm{x}}\frac{\dd\bm{x}}{\sqrt{(2\pi)^{n}\det\Sigma}}\nonumber\\
&\qquad=\frac{\ee^{\frac12\bm{r}^{\T}(\Sigma^{-1}+2P)^{-1}\bm{r}}}{\sqrt{\det(I+2\Sigma P)}},
\end{align}
which, multiplied by $\ee^{-c}$, gives Eq.~\eqref{eq:phi}.

\paragraph*{Hamiltonian form.} If $U$ and $V$ solve Eq.~\eqref{eq:hamilton}, then $P=VU^{-1}$ obeys
$\dot P=\dot VU^{-1}-VU^{-1}\dot UU^{-1}=(-\ii M+A^{\T}P)-P(-A+2QP)$, which is Eq.~\eqref{eq:riccatiP}. Also,
$\frac{\dd}{\dd t}\ln\det U=\tr(U^{-1}\dot U)=-\tr A+2\tr(QP)$, so that $c=\tfrac12\ln\det U+\tfrac12t\,\tr A$ for
$\bm{b}=0$. Inserting in Eq.~\eqref{eq:phi} and using $\det(I+2\Sigma P)\det U=\det(U+2\Sigma V)$ gives Eq.~\eqref{eq:phiH}. For the
exchange model, write $\ee^{\mathcal{H}t}=S\,\ee^{Et}S^{-1}$ with $E=\mathrm{diag}(\epsilon_1,\dots,\epsilon_4)$, $R=[I,\,2\Sigma]\,S$ and
$C=S^{-1}[I;\,0]$; then $U+2\Sigma V=R\,\ee^{Et}C$ and, by the Cauchy--Binet formula,
\begin{equation}
\det(U+2\Sigma V)=\sum_{k<l}\det R_{:,\{kl\}}\,\det C_{\{kl\},:}\;\ee^{(\epsilon_k+\epsilon_l)t},
\label{eq:cauchybinet}
\end{equation}
which we evaluate in log-sum-exp form with a continuous branch of the square root.

\section{Anharmonic line shape}
\label{app:duffing}

\paragraph*{Lemma~\ref{lem:envelope}.} Since $\theta$ has finite variation, It\^o's rule gives
$\dd u=\ee^{\ii \theta}\bigl(\dd v+\ii g_{\rm A}|v|^{2}v\,\dd t\bigr)$. With $|u|=|v|$ this is Eq.~\eqref{eq:duffing} driven by
the noise $\ee^{\ii \theta}\dd\tilde W_c$, which, because $\theta$ is adapted and complex white noise is invariant under
rotations, has the same law as $\dd W_c$.

\paragraph*{Evaluation.} Write $v=x_1+\ii x_2$, where $x_1,x_2$ are independent real OU processes,
$\dd x_i=-\Gamma x_i\,\dd t+\sqrt{2D_u}\,\dd W_i$, with $D_u=\Gamma s$ and variance $s$. The reflection $x_2\to-x_2$
leaves $|v|^{2}$ invariant and kills the cross terms of $v(t)v^{*}(0)$, so that
\begin{equation}
\langle u(t)u^{*}(0)\rangle=2\,G_1(t)\,G_0(t),
\label{eq:G1G0}
\end{equation}
\begin{equation}
G_1=\Bigl\langle x_1(t)x_1(0)\,\ee^{\ii g_{\rm A}\int_0^tx_1^{2}}\Bigr\rangle,\qquad
G_0=\Bigl\langle \ee^{\ii g_{\rm A}\int_0^tx_2^{2}}\Bigr\rangle .
\end{equation}
$G_0$ follows from Theorem~\ref{thm:riccati} with $n=1$, $A=-\Gamma$, $Q=2D_u$, $M=g_{\rm A}$. For $G_1$ the linear prefactor
is carried by the extended ansatz $\upsilon=\beta(t)\,x\,\ee^{-Px^{2}-c}$, which gives
\begin{subequations}
\label{eq:scalarRic}
\begin{align}
\dot P&=-2\Gamma P-4D_uP^{2}-\ii g_{\rm A},\\
\dot c&=2D_uP,\qquad \dot\beta=-(\Gamma+4D_uP)\beta,
\end{align}
\end{subequations}
with $P(0)=c(0)=0$, $\beta(0)=1$, and
\begin{equation}
G_0=\frac{\ee^{-c}}{(1+2sP)^{1/2}},\qquad G_1=\frac{s\,\beta\,\ee^{-c}}{(1+2sP)^{3/2}} .
\end{equation}
The substitution $P=\dot y/(4D_uy)$ linearizes the Riccati equation,
\begin{equation}
\ddot y+2\Gamma\dot y+4\ii g_{\rm A}D_u\,y=0,\qquad y(0)=1,\ \dot y(0)=0,
\end{equation}
whose solution is $y=\ee^{-\Gamma t}\bigl[\cosh \varpi t+(\Gamma/\varpi)\sinh \varpi t\bigr]$ with
$\varpi=\Gamma(1-4\ii g_{\rm A}s/\Gamma)^{1/2}$. Then $\ee^{-c}=y^{-1/2}$, $\beta=\ee^{-\Gamma t}/y$ and $1+2sP=1+\dot y/(2\Gamma y)$,
and Eq.~\eqref{eq:G1G0} becomes
\begin{align}
\langle u(t)u^{*}(0)\rangle&=\frac{2s\,\ee^{-\Gamma t}}{\bigl[y+\dot y/(2\Gamma)\bigr]^{2}}\nonumber\\
&=\frac{2s\,\ee^{\Gamma t}}{\bigl[\cosh \varpi t+\frac12(\frac{\Gamma}{\varpi}+\frac{\varpi}{\Gamma})\sinh \varpi t\bigr]^{2}} .
\end{align}
With $\frac12(\Gamma/\varpi+\varpi/\Gamma)=\Gamma(1-2\ii \alpha_{\rm A})/\varpi$ and $\langle|u|^{2}\rangle=2s$, this is Eq.~\eqref{eq:DK}.

\section{Envelope limit of exchange coupling}
\label{app:envelope}

Write $q=\mathrm{Re}(z\,\ee^{-\ii \Omega t})$ and $\dot q=\mathrm{Re}(-\ii \Omega z\,\ee^{-\ii \Omega t})$, so that the energy of the
low-frequency mode is $\mathcal{E}=\Omega^{2}|z|^{2}/2$ and
\begin{equation}
q^{2}=\tfrac12|z|^{2}+\tfrac12\mathrm{Re}\bigl(z^{2}\ee^{-2\ii \Omega t}\bigr).
\label{eq:q2}
\end{equation}
For $\Omega\gg\gamma$, averaging Eq.~\eqref{eq:langevin} over the fast rotation gives independent OU quadratures
$z=x_1+\ii x_2$,
\begin{equation}
\dd x_i=-\gamma_{\rm e}\,x_i\,\dd t+\sqrt{2\gamma_{\rm e}\sigma^{2}}\,\dd W_i,\qquad \gamma_{\rm e}=\frac{\gamma}{2},\quad \sigma^{2}=\frac{T}{\Omega^{2}} .
\end{equation}
Keeping only the slow term of Eq.~\eqref{eq:q2},
\begin{equation}
\Phi_{\rm X}\to\Bigl\langle\ee^{\ii \frac g2\int_0^t(x_1^{2}+x_2^{2})}\Bigr\rangle=\phi_1(t)^{2},\qquad
\phi_1=\Bigl\langle\ee^{\ii \frac g2\int_0^tx^{2}}\Bigr\rangle .
\end{equation}
Theorem~\ref{thm:riccati} with $n=1$, $A=-\gamma_{\rm e}$, $Q=2\gamma_{\rm e}\sigma^{2}$, $M=g/2$ gives, after the same
linearization as in Appendix~\ref{app:duffing},
\begin{equation}
\begin{split}
\phi_1&=\bigl[y+\dot y/(2\gamma_{\rm e})\bigr]^{-1/2},\\
y&=\ee^{-\gamma_{\rm e} t}\Bigl[\cosh \varpi_{\rm e} t+\frac{\gamma_{\rm e}}{\varpi_{\rm e}}\sinh \varpi_{\rm e} t\Bigr],
\end{split}
\end{equation}
with $\varpi_{\rm e}=\gamma_{\rm e}(1-2\ii g\sigma^{2}/\gamma_{\rm e})^{1/2}=\gamma_{\rm e}(1-4\ii \alpha_{\rm e})^{1/2}$. Squaring gives Eq.~\eqref{eq:env}.

\paragraph*{Order of the error.} The neglected terms are of two kinds. (i) The oscillating part of
Eq.~\eqref{eq:q2} adds to the phase $\vartheta=\frac g4\int_0^t\mathrm{Re}(z^{2}\ee^{-2\ii \Omega s})\,\dd s$. The averaged process is
invariant under $z\to z\,\ee^{\ii \phi}$, which multiplies $z^{2}$ by $\ee^{2\ii \phi}$ and leaves $|z|^{2}$ unchanged; hence every term
of first order in $\vartheta$ averages to zero, and the leading correction is quadratic in $\vartheta$. Integration by parts shows
that $\vartheta$ is of order $g\sigma^{2}/\Omega$ (bounded part), and its secular part has a rate of order
$(g\sigma^{2})^{2}\gamma_{\rm e}/\Omega^{2}$, set by the spectral density of $z^{2}$ at $2\Omega$. (ii) The exact $C_q$ of
Eq.~\eqref{eq:Cq} differs from the envelope form by $\omega_1-\Omega=O(\gamma^{2}/\Omega)$, which drops out of $|z|^{2}$, and by the
term $(\gamma/2\omega_1)\sin\omega_1|t|$, which in $C_q^{2}$ contributes $O(\gamma^{2}/\Omega^{2})$ to the slow part and otherwise
oscillates at $2\omega_1$. At fixed $g\sigma^{2}=gT/\Omega^{2}$, $\gamma$ and $T$, both corrections are therefore of order
$\Omega^{-2}$, in agreement with the factor $4.00$ per doubling of $\Omega$ found numerically.

\section{Prony embedding of the fractional kernel}
\label{app:prony}

Using $t^{-\alpha}=\Gamma(\alpha)^{-1}\int_0^\infty s^{\alpha-1}\ee^{-st}\dd s$ and $s=\ee^{u}$,
\begin{equation}
\mathcal{K}(t)=\frac{\gamma_\alpha}{\Gamma(\alpha)\Gamma(1-\alpha)}\int_{-\infty}^{\infty}\ee^{\alpha u}\,\ee^{-\ee^{u}t}\,\dd u
\simeq\sum_kc_k\,\ee^{-s_kt},
\end{equation}
with trapezoidal nodes $u_k=\ln s_{\min}+kh$ up to $s_{\max}=10^{3}$ and
\begin{equation}
s_k=\ee^{u_k},\qquad c_k=\frac{w_k\,h\,\gamma_\alpha\,\ee^{\alpha u_k}}{\Gamma(\alpha)\Gamma(1-\alpha)},
\end{equation}
where $w_k=1$ except $w_k=1/2$ at the end points. All $c_k>0$, so the embedding~\eqref{eq:embed} is a valid
Markovian process. Modes with $s_k>s_{\rm cut}$ are lumped into the instantaneous friction
$\gamma_\infty=\sum_{s_k>s_{\rm cut}}c_k/s_k$. Truncation at $s_{\min}$ removes the tail
$\int_0^{s_{\min}}s^{\alpha-1}\ee^{-st}\dd s\approx s_{\min}^{\alpha}/\alpha$ at long times. With $s_{\min}=10^{-7}$ and
$s_{\rm cut}=20$, the relative kernel error is $2.3\times10^{-3}$ on $t\in[0.05,40]$, and the stationary variances satisfy
the fluctuation--dissipation theorem to machine precision. The correlation function is propagated with
Eq.~\eqref{eq:hamilton} up to a cutoff $t_c$, beyond which $\ln\Phi$ is continued linearly with the slope fitted on
$[t_c-30,t_c]$ (the slope changes by less than $4\times10^{-3}$ relative between the last two 30-unit intervals).
Table~S3 of the Supplemental Material~\cite{SM} reports the convergence of the divergences and of $N^{*}$ in $h$, $t_c$, $s_{\rm cut}$ and $s_{\min}$.

\bibliography{references}

\end{document}